\documentclass[12pt]{article}

\usepackage[letterpaper,margin=1in]{geometry}
\usepackage{fontspec}

\IfFontExistsTF{texgyretermes-regular.otf}{
  \setmainfont{texgyretermes-regular.otf}[
    BoldFont=texgyretermes-bold.otf,
    ItalicFont=texgyretermes-italic.otf,
    BoldItalicFont=texgyretermes-bolditalic.otf
  ]
}{
  \setmainfont{lmroman10-regular.otf}[
    BoldFont=lmroman10-bold.otf,
    ItalicFont=lmroman10-italic.otf,
    BoldItalicFont=lmroman10-bolditalic.otf
  ]
}
\usepackage{setspace}
\usepackage[style]{abstract}
\usepackage{microtype}
\usepackage{graphicx}
\usepackage{booktabs,longtable,array,calc}
\usepackage{pdflscape}
\usepackage{amsmath,amssymb}
\usepackage{caption}
\usepackage{hanging}
\usepackage{hyperref}
\usepackage{xurl}
\usepackage{newunicodechar}
\usepackage{bookmark}
\usepackage{etoolbox}
\usepackage{placeins}
\usepackage{titlesec,multirow,needspace}

\newunicodechar{√}{\ensuremath{\checkmark}}
\newunicodechar{×}{\ensuremath{\times}}
\newunicodechar{↓}{\ensuremath{\downarrow}}
\newunicodechar{↑}{\ensuremath{\uparrow}}
\newunicodechar{±}{\ensuremath{\pm}}

\hypersetup{
  colorlinks=true,
  linkcolor=black,
  citecolor=black,
  urlcolor=blue,
  pdftitle={How Fine-Grained Audience Profiling Shapes LLM Audience Simulation: A Study of Chinese Cultural Short Videos}
}

\AtBeginEnvironment{longtable}{\singlespacing\fontsize{10}{12}\selectfont}
\title{\textbf{How Fine-Grained Audience Profiling Shapes LLM Audience Simulation:\\A Study of Chinese Cultural Short Videos}}
\author{
Ye Wang\textsuperscript{1,2,\#},
Wenduo Du\textsuperscript{3,\#},
Hongxi Liu\textsuperscript{3,\#},
Yaling Deng\textsuperscript{1,2,*},\\
Xiaoshang Dong\textsuperscript{4,*},
Hongjiang Xiao\textsuperscript{2,*},
Yuan Zhang\textsuperscript{2}
}
\date{}

\begin{document}
\begin{titlepage}
\centering
\maketitle
\thispagestyle{empty}
\begin{singlespace}
\textsuperscript{1}State Key Laboratory of Media Convergence and Communication, Communication University of China, Beijing 100024, China\par
\textsuperscript{2}Neuroscience and Intelligent Media Institute, Communication University of China, Beijing 100024, China\par
\textsuperscript{3}School of Information and Communication Engineering, Communication University of China, Beijing 100024, China\par
\textsuperscript{4}Omni-media Technology and Communication Cognition Key Laboratory of Sichuan Province, Sichuan Daily Press Group, Chengdu 610041, China\par
\vspace{1em}
\textsuperscript{\#}These authors contributed equally\par
\textbf{*Corresponding authors:}\par
Yaling Deng, email: \href{mailto:yalingdeng@cuc.edu.cn}{yalingdeng@cuc.edu.cn}\par
Xiaoshang Dong, email: \href{mailto:460522740@qq.com}{460522740@qq.com}\par
Hongjiang Xiao, email: \href{mailto:xiaohj@cuc.edu.cn}{xiaohj@cuc.edu.cn}\par
\end{singlespace}
\end{titlepage}

\begin{abstract}
\addcontentsline{toc}{section}{Abstract}

Short videos have become an important medium for disseminating Chinese culture, yet evaluating their communication effectiveness has long relied on human-subject testing, which is often costly. Focusing on Chinese cultural short videos, this study draws on evaluations from human audiences to examine how fine-grained audience profiles affect the performance of large language models (LLMs) in audience simulation. Five LLMs are compared across multiple experimental conditions, including the full persona condition, profile-ablation conditions, Chain of Thought prompting, and coarse-grained baselines. Performance is evaluated using mean absolute error, exact match rate for scalar ratings, ±1 tolerance rate for scalar ratings, and emotion-type accuracy. The results show that fine-grained audience profiles reduce prediction errors for most models, bringing model-generated evaluations closer to human ratings. Among the profile components, demographic information emerges as the most important and consistent predictive cue, whereas personality information has only a limited effect, and the individualism score yields no clear improvement. Further analysis indicates that the models are more capable of evaluating the content presented in the videos than of accurately reproducing audiences’ emotional experiences and behavioral intentions. These findings support the low-cost assessment of the communication effectiveness of Chinese cultural short videos.

\end{abstract}


\section{Introduction}\label{introduction}

\subsection{Research Background}\label{research-background}

Short videos have become an important vehicle for the dissemination of Chinese culture. Platforms represented by Douyin and TikTok have lowered the barriers to cultural content creation, distribution, and participation, enabling Chinese culture to enter the everyday information environments of diverse audiences more rapidly. Existing studies have explained the formation of this communication landscape from perspectives such as platformization pathways, content production mechanisms, and modes of user participation (Kaye et al., 2021; Lin \& de Kloet, 2023; Zhang, 2021). They also point out that mechanisms such as template reuse, sound imitation, and participatory creation promote new forms of interaction and connection among users around similar modes of expression (Zulli \& Zulli, 2022). These studies help explain why short videos can spread widely. However, for Chinese cultural short videos, being “seen” is only the starting point of communication. The more crucial issue for assessing communication effectiveness is how audiences understand, evaluate, and further decide whether to share the content. Related research has also shown that the communication effectiveness of Chinese cultural short videos is influenced by multiple factors, including content characteristics, platform mechanisms, and user participation, and that there is no simple correspondence between platform traffic and audiences’ content understanding, cultural identification, or willingness to participate (Chen et al., 2026; Du \& Chen, 2026; S. Wang et al., 2025).

The same Chinese cultural short video may evoke different levels of familiarity, relevance, credibility judgments, emotional experience, and sharing intention across different audiences. Although platforms provide personalized recommendations based on users’ behavioral trajectories, such recommendations do not amount to a direct measurement of audiences’ subjective cognition and evaluative tendencies (Bhandari \& Bimo, 2022). Users’ interpretations of the same content may also vary with life experience and usage context (Schellewald, 2023). Metrics such as views, likes, comments, and shares can reflect overall post-publication dissemination performance, but they are simultaneously shaped by factors such as content quality, platform distribution mechanisms, and user choice, making it difficult to reveal differences across specific audiences. Methods such as questionnaires and interviews can provide direct audience data, but when facing large volumes of videos, repeatedly iterated content, or comparisons across multiple alternatives, the cost of continuously recruiting real audiences becomes prohibitively high.

Generative artificial intelligence offers a new research pathway for addressing this problem. Methodological studies in the social sciences have begun using large language models (LLMs) for text analysis, experiment pretesting, and behavioral prediction, emphasizing that data fidelity, bias control, and human validation are basic prerequisites for their use in social research (Abdurahman et al., 2024; Bail, 2024; Grossmann et al., 2023). Existing studies show that LLMs can, to some extent, predict aggregate outcomes in social science experiments, but accuracy at the aggregate level does not necessarily mean that they can faithfully reproduce individual reactions (Ashokkumar et al., 2026). More recent studies have begun to provide LLMs with specific audience profiles in order to simulate their subjective responses to short videos, yet the consistency between model outputs and real individual evaluations remains limited (Shrestha et al., 2026). On this basis, the present study introduces LLM-based audience agents constructed from real individual profiles to simulate different audiences’ cognitive and emotional evaluations of Chinese cultural short videos, thereby providing an auxiliary method for pre-release evaluation of communication effectiveness.

\subsection{Literature Review}\label{literature-review}

Existing research indicates that LLMs can generate differentiated responses based on information such as demographic background and can, to some extent, reproduce survey opinions, patterns found in classic experiments, and aggregate treatment effects. They therefore have potential for assisting experiment pretesting and option screening (Aher et al., 2023; Argyle et al., 2023; Ashokkumar et al., 2026; Santurkar et al., 2023). However, similarity at the aggregate level does not imply that models can accurately reproduce the real differences of specific individuals or within groups. Previous studies have pointed out that LLM-generated data may suffer from problems such as overestimation of effect sizes, overly concentrated response distributions, distorted variable relationships, and sensitivity to prompt wording and time of data collection. They may also misrepresent identity groups or compress within-group variation (Bisbee et al., 2024; Tjuatja et al., 2024; A. Wang et al., 2025). Therefore, when LLMs are used for audience simulation, their predictions must be validated and calibrated against real audience data.

In the field of media evaluation, LLMs have also been used to assess scientific talks and video content. Related studies find that model judgments of speech clarity, attractiveness, and overall quality show a certain degree of consistency with human evaluations (Schmälzle et al., 2025). However, in the quality evaluation of science communication videos, the consistency between multimodal model ratings and expert scores remains relatively low across most evaluation dimensions (Zhou et al., 2026). Recent studies have also attempted to use LLMs to predict video popularity and geographic dissemination range based on textual descriptions, titles, and subtitles. The results suggest that, even without task-specific fine-tuning, LLMs can make relatively accurate predictions of overall dissemination performance based on content representations (Kayal et al., 2025). These studies indicate that generative AI has some potential for content evaluation and aggregate dissemination prediction, while also showing that its effectiveness is highly task-dependent and cannot be directly equated with the ability to predict individual audience responses.

Some studies have also used participant profiles to predict subjective responses to short videos and found that models can combine video content and participant information to generate differentiated evaluations. However, the consistency between these predictions and real human ratings at the individual level remains low. Different models’ rating distributions also exhibit clear problems such as downward mean shifts and central tendency bias (Shrestha et al., 2026). Nevertheless, that study mainly focused on U.S. audiences and general social media videos, so whether its conclusions apply to Chinese audiences and Chinese cultural short videos remains to be tested. In terms of research content, previous work has not sufficiently examined audience responses such as familiarity with, identification with, perceived credibility of, relevance of, and willingness to share specific cultural content. Nor has it systematically compared the roles of different profile modules, such as demographic characteristics, personality traits, and individualism orientation. Meanwhile, research on Chinese cultural short videos has largely focused on post-publication traffic outcomes or has discussed communication effectiveness at the platform, account, or group level, with relatively little work matching the same video to specific audience profiles one by one. Accordingly, there is still a lack of systematic validation regarding whether existing conclusions apply to Chinese cultural short videos and real Chinese audiences, and whether LLMs can predict the multidimensional evaluations of the same cultural content by different audiences.

\subsection{Research Questions}\label{research-questions}

In summary, existing research still has three major limitations. First, evidence for profile-based short-video audience simulation remains limited, and it is still unclear whether LLM-driven audience agents can predict Chinese audiences’ multidimensional evaluations of Chinese cultural short videos. Second, previous studies have typically treated audience profiles as a holistic input and have seldom compared the effects of different profile dimensions---such as demographic information, personality traits, and individualism orientation---on prediction outcomes. Third, whether internal reasoning prompts such as Chain of Thought (CoT) can improve simulation performance, and how much gain fine-grained profiling can provide relative to baseline conditions, has not been specifically tested.

Based on the above issues, and taking audience heterogeneity and differentiated media effects as the theoretical point of departure (Valkenburg \& Peter, 2013), this study addresses the following three research questions:

\textbf{RQ1:} In the communication context of Chinese cultural short videos, can LLM-driven audience agents simulate real audiences?

\textbf{RQ2:} Which dimensions of audience profiling are necessary for audience agents?

\textbf{RQ3:} For which evaluation dimensions of Chinese cultural short videos do audience agents achieve the highest alignment in prediction?

\section{Methods}\label{methods}

\subsection{Experimental Design}\label{experimental-design}

\begin{figure}[htbp]
\centering
\includegraphics[width=\textwidth]{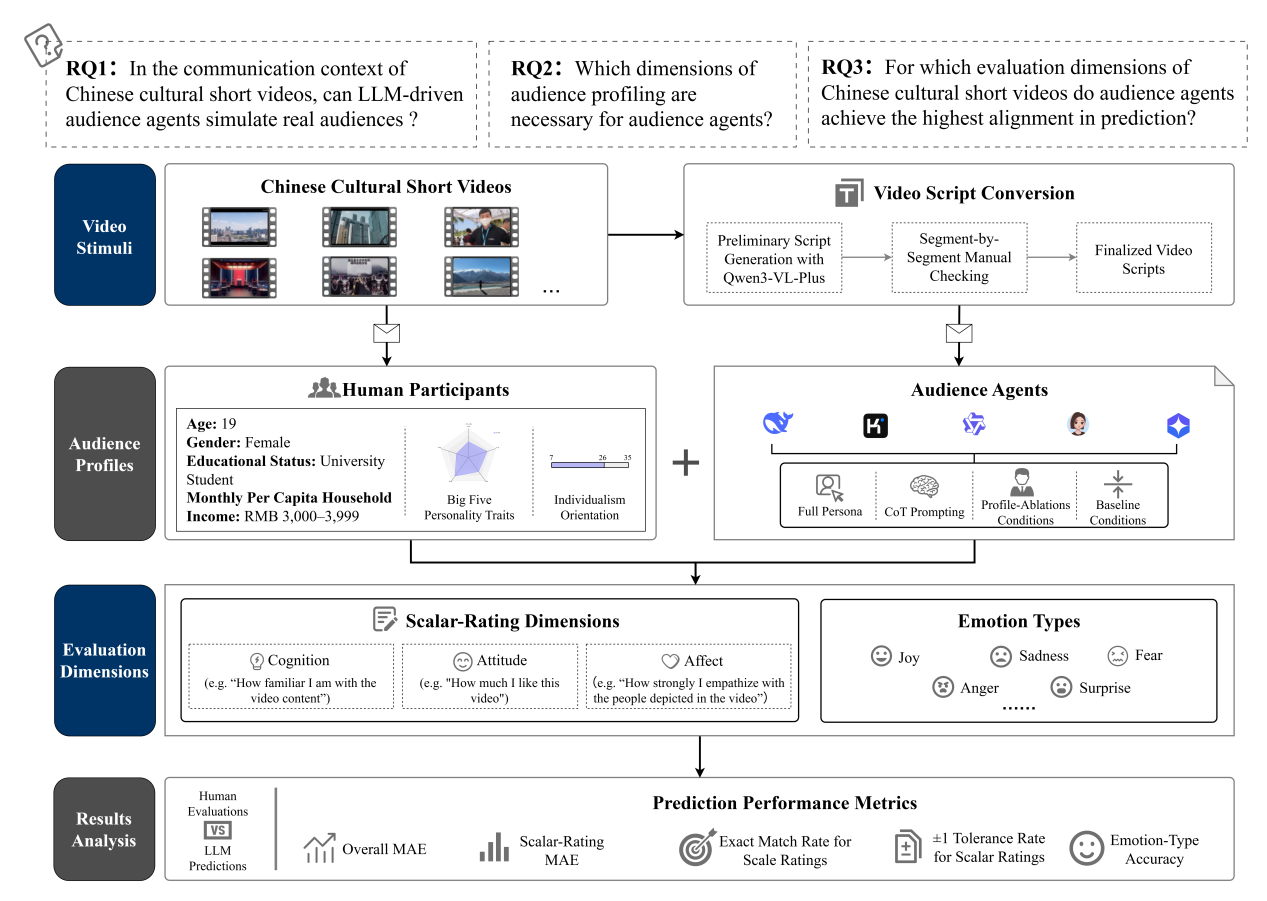}
\caption{Research Framework}
\label{fig:research-framework}
\end{figure}

Using real audience evaluations as an external benchmark, this study examines the ability of LLM-based audience agents to predict audience responses to Chinese cultural short videos. Specifically, the study first collected individual-level information from real audience members through questionnaires to construct audience profiles and recorded their subjective evaluations after watching the videos. It then built audience agents based on the same profile information and obtained their evaluations after they read the corresponding video scripts. Finally, by comparing the consistency between audience agents and real audience members across different evaluation dimensions, the study assessed simulation performance under different experimental conditions. The experimental protocol was approved by the Ethics Committee of Communication University of China (Approval No. XSLL20251107-7), and written informed consent was obtained from all participants included in the study. The overall research framework is shown in Figure~\ref{fig:research-framework}.

\FloatBarrier

\subsection{Human Audience Data
Collection}\label{human-audience-data-collection}

\subsubsection{Video Stimuli}\label{video-stimuli}

This study selected 14 Chinese cultural short videos as experimental materials, covering seven themes: urban development, transportation, technological development, history and culture, ethnic unity, people’s livelihoods, and the ecological environment, with two videos for each theme.

\subsubsection{Human Participants and Procedure}\label{human-participants-and-procedure}

A total of 65 Chinese participants were recruited for the experiment. They were between 18 and 24 years old, with a mean age of 20.09 years (SD = 1.23), including 42 women. Before viewing the videos, participants first completed a questionnaire to provide audience-profile information, including demographic characteristics, Big Five personality traits (Soto \& John, 2017), and individualism orientation (Hui, 1988). Each participant then watched 7 videos and completed the corresponding subjective evaluations after each video.

The videos were assigned in a pseudo-random manner to ensure that each video was viewed by the same number of participants. On average, each video was viewed by 33 audience members.

\subsubsection{Audience Subjective Evaluations}\label{audience-subjective-evaluations}

This study included 13 subjective evaluation items in total, consisting of 12 scalar-rating items and 1 multiple-select emotion-type item. Among the 12 scalar-rating items, the first item was a country evaluation, which varied depending on the video theme. The wording of the question was: “Please rate the country shown in the video on the corresponding theme.” This item corresponded respectively to the seven themes of urban development, transportation, technological development, history and culture, ethnic unity, people’s livelihoods, and the ecological environment. The remaining 11 items were fixed evaluation items measuring audiences’ identification with the video content, perceived relevance to their own lives, viewing attention, empathic intensity toward the people in the video, familiarity with the content, evaluation of filming technique, liking, willingness to share, perceived credibility of the content, emotional arousal, and emotional valence. All scalar evaluations used a 9-point Likert scale, with higher scores indicating stronger corresponding judgments or experiences.

The multiple-select emotion-type item included 17 options: joy, sadness, fear, anger, disgust, surprise, envy, jealousy, hatred, boredom, frustration, pride, shame, reflection, relaxation, being moved, and amusement. Audience members were asked to select the emotions they experienced while watching the video.

At the level of communication outcomes, the scalar-rating items were further grouped into three first-level dimensions---cognition, attitude, and affect---in order to examine the performance of audience agents across different evaluative domains. Specifically: the cognitive dimension included country evaluation, perceived relevance to one’s life, viewing attention, content familiarity, and filming technique evaluation; the attitudinal dimension included identification with the content, liking, willingness to share, and perceived credibility of the content; the affective dimension included empathic intensity toward the people in the video, emotional arousal, and emotional valence.

\subsection{LLM Audience Agent Data
Collection}\label{llm-audience-agent-data-collection}

\subsubsection{Video Script Conversion}\label{video-script-conversion}

To provide LLM-based audience agents with information consistent with the original video content, this study first used the vision-language model Qwen3-VL-Plus to generate preliminary scripts for the videos. After the initial drafts were produced, the researchers manually checked them against the original videos segment by segment, focusing on correcting omissions, recognition errors, sequencing inaccuracies, and unclear expressions. The finalized script texts were then used as the video-content input for the audience agents. The specific prompting instructions for script generation are provided in Appendix~\ref{app:video-script}.

\subsubsection{Construction of Audience Agents}\label{construction-of-audience-agents}

The profile dimensions of the audience agents were kept consistent with those of the human participants, including three components: demographic information, personality traits, and individualism orientation. In addition to the full persona condition containing all profile information, this study also designed three ablation conditions that respectively removed demographic information, personality traits, and individualism orientation, in order to test the importance of different profile dimensions for aligning audience agents with real audience members.

On this basis, the study further introduced a CoT condition, which guided audience agents to reason step by step, in order to examine whether an additional reasoning process could improve role simulation performance.

At the same time, the study included an AI assistant baseline and a nationality baseline to measure the baseline level of LLM evaluations of Chinese cultural short videos. The nationality baseline included three identity prompts---“Chinese,” “Japanese,” and “American”---with the aim of comparing the differences between model evaluations induced by different coarse-grained nationality labels and the evaluations of real Chinese audiences.

The study used prompt engineering to guide LLMs to play the role of audience members. The prompts are provided in Appendix~\ref{app:audience-prompt} and~\ref{app:variable-substitution}, and the information included in each experimental condition is shown in Table~\ref{tab:conditions}.

\Needspace{0.65\textheight}
\begin{longtable}[]{@{}
  >{\centering\arraybackslash}m{(\columnwidth - 10\tabcolsep) * \real{0.2400}}
  >{\centering\arraybackslash}m{(\columnwidth - 10\tabcolsep) * \real{0.1800}}
  >{\centering\arraybackslash}m{(\columnwidth - 10\tabcolsep) * \real{0.1400}}
  >{\centering\arraybackslash}m{(\columnwidth - 10\tabcolsep) * \real{0.1700}}
  >{\centering\arraybackslash}m{(\columnwidth - 10\tabcolsep) * \real{0.0600}}
  >{\centering\arraybackslash}m{(\columnwidth - 10\tabcolsep) * \real{0.2100}}@{}}
\caption{Experimental Conditions and Their Information Composition}\label{tab:conditions}\\
\toprule
\textbf{Experimental condition} & \textbf{Demographics} &
\textbf{Personality} & \textbf{Individualism orientation} & \textbf{CoT}
& \textbf{Fixed identity prompt} \\
\midrule
\endfirsthead
\toprule
\textbf{Experimental condition} & \textbf{Demographics} &
\textbf{Personality} & \textbf{Individualism orientation} & \textbf{CoT}
& \textbf{Fixed identity prompt} \\
\midrule
\endhead
\bottomrule
\endlastfoot
\textbf{Full persona} & √ & √ & √ & × & × \\
\textbf{Demographic information ablation} & × & √ & √ & × & × \\
\textbf{Personality information ablation} & √ & × & √ & × & × \\
\textbf{Individualism-orientation ablation} & √ & √ & × & × & × \\
\textbf{CoT} & √ & √ & √ & √ & × \\
\textbf{Chinese baseline} & × & × & × & × & ``You are a Chinese
person'' \\
\textbf{Japanese baseline} & × & × & × & × & ``You are a Japanese
person'' \\
\textbf{American baseline} & × & × & × & × & ``You are an American
person'' \\
\textbf{AI assistant baseline} & × & × & × & × & ``You are an AI
assistant'' \\
\end{longtable}

To compare the ability of different LLM-driven audience agents to
predict the communication effectiveness of Chinese cultural short
videos, this study selected five mainstream LLMs: DeepSeek-V4-Pro,
Doubao-Seed-2.0-Pro-260215, GLM-5.1, Kimi-K2.6, and Qwen3.7-Max. To
ensure comparability across experimental conditions, the temperature
parameter was set to 0.0 for all models. The evaluation dimensions used
for the audience agents were kept identical to those used for the human
audience.

\subsection{Evaluation Metrics}\label{evaluation-metrics}

To quantify the consistency between audience-agent evaluations and real
audience evaluations, this study adopted five metrics: overall mean
absolute error (MAE), scalar-rating MAE, exact match rate for scalar
ratings, ±1 tolerance rate for scalar ratings, and emotion-type
accuracy. Lower values on the first two MAE-based metrics indicate
smaller prediction errors between audience agents and real audience
members, whereas higher values on the remaining three proportion-based
metrics indicate stronger consistency.

All metrics were calculated using the audience--video--evaluation field
as the smallest matched unit. Under the full persona, three
profile-ablation, and CoT conditions, model outputs were matched item by
item with the real ratings of the same audience member. By contrast, the
four baseline conditions did not contain specific audience information.
Under each video × baseline condition, each model generated only one
result, which was then separately paired with the ratings of all real
participants who had actually watched that video. Therefore, all metrics
were first computed at the individual level and then averaged.

Let \(y_{ivd}\) denote the real rating given by audience member \(i\) to
video \(v\) on evaluation field \(d\), and let \({\widehat{y}}_{mcivd}\)
denote the corresponding predicted rating generated by model \(m\) under
experimental condition \(c\). Let \(D_{s}\) denote the set of 12
scalar-rating fields, \(D_{e}\) the set of 17 emotion-type fields, and
\(D_{all}\) the union of the two. Let \(\Omega_{v,all}\),
\(\Omega_{vs}\)\emph{,} and \(\Omega_{ve}\) denote the sets of valid
paired observations for video \(v\) over all fields, scalar-rating
fields, and emotion-type fields, respectively, where both model and
human ratings are available. Let \(N_{v,all}\), \(N_{vs}\) and
\(N_{ve}\) denote the corresponding numbers of observations. All five
metrics were first computed at the video level, as follows.

\textbf{Overall Mean Absolute Error (MAE)} measures the average absolute
error between model predictions and real audience ratings across all 29
evaluation dimensions, that is, both scalar-rating items and the
multiple-select emotion-type items:

\begin{equation}
{MAE}_{mcv}^{(all)} = \frac{1}{N_{v,all}}\sum_{(i,d) \in \Omega_{v,all}}^{}\left| {\widehat{y}}_{mcivd} - y_{ivd} \right|
\label{eq:overall-mae}
\end{equation}

\textbf{Scalar-Rating MAE} measures the average absolute error between
model predictions and real ratings only on the scalar-rating items. The
MAEs for the cognitive, attitudinal, and affective dimensions were
computed in the same way, except that the field set was restricted to
the corresponding dimension defined in the Audience Subjective Evaluations subsection:

\begin{equation}
{MAE}_{mcv}^{(s)} = \frac{1}{N_{vs}}\sum_{(i,d) \in \Omega_{vs}}^{}\left| {\widehat{y}}_{mcivd} - y_{ivd} \right|
\label{eq:scalar-mae}
\end{equation}

\textbf{Exact Match Rate for Scalar Ratings} indicates the proportion of
scalar-rating items for which the model prediction exactly matched the
real audience rating. Let \(\mathbf{1}( \cdot )\) denote the indicator
function, which equals 1 when the condition holds and 0 otherwise:

\begin{equation}
{Exact}_{mcv} = \frac{1}{N_{vs}}\sum_{(i,d) \in \Omega_{vs}}^{}\mathbf{1}\left( {\widehat{y}}_{mcivd} = y_{ivd} \right)
\label{eq:exact-match}
\end{equation}

\textbf{±1 Tolerance Rate for Scalar Ratings} indicates the proportion
of scalar-rating items for which the absolute difference between the
model prediction and the real audience rating was no greater than 1
point. In other words, a prediction was counted as correct if it either
exactly matched the real score or differed by only 1 point:

\begin{equation}
{Tol}_{mcv}^{( \pm 1)} = \frac{1}{N_{vs}}\sum_{(i,d) \in \Omega_{vs}}^{}\mathbf{1}\left( \left| {\widehat{y}}_{mcivd} - y_{ivd} \right| \leq 1 \right)
\label{eq:tolerance}
\end{equation}

\textbf{Emotion-Type Accuracy} was calculated only for the emotion-type
fields and indicates the proportion of cases in which the model and the
human audience gave the same binary judgment (``present'' vs.
``absent'') for each emotion type:

\begin{equation}
{Acc}_{mcv}^{(emo)} = \frac{1}{N_{ve}}\sum_{(i,d) \in \Omega_{ve}}^{}\mathbf{1}\left( {\widehat{y}}_{mcivd} = y_{ivd} \right)
\label{eq:emotion-accuracy}
\end{equation}

The above metrics were first computed at the model × condition × video
level. For the average results reported by condition across the five
models in the main text, the arithmetic mean and, where reported, the
sample standard deviation were calculated from the 70 video-level metric
values obtained from 5 models × 14 videos. Thus, all models and all
videos were weighted equally at this aggregation stage. For the
model-specific results reported in Appendix~\ref{app:model-results}, the
arithmetic mean and sample standard deviation were calculated from the
14 video-level metric values obtained for the same model under the
corresponding condition.

\section{Results}\label{results}

\subsection{Fine-Grained Audience Profiling Brings Most LLMs Closer to
Human
Evaluations}\label{fine-grained-audience-profiling-brings-most-llms-closer-to-human-evaluations}

To determine whether LLM-based audience agents can approximate real
Chinese audiences, the first question is whether, when provided with a
complete audience profile, the models achieve lower prediction error
than the AI assistant baseline, which is given no specific profile
information. As shown in Table~\ref{tab:model-mae}, among the five LLMs, DeepSeek, Doubao,
GLM, and Qwen all achieved lower scalar-rating MAE under the full
persona condition than under the AI assistant baseline; only Kimi
performed better under the AI assistant baseline. Among them, GLM
obtained the lowest scalar-rating MAE under the full persona condition.

From the overall average results, the scalar-rating MAE across the five
models decreased from 1.742 under the AI assistant baseline to 1.637
under the full persona condition, representing a relative reduction of
6.1\%. Taken together with Tables~\ref{tab:model-mae} and~\ref{tab:condition-performance}, the full persona condition
yielded lower overall MAE and scalar-rating MAE; its emotion-type
accuracy was the same as that of the AI assistant baseline, but its
exact match rate and ±1 tolerance rate for scalar ratings were not
higher than the baseline. Therefore, fine-grained profiling can reduce
prediction error, but it does not improve all consistency metrics
simultaneously.

\Needspace{0.40\textheight}
\begin{longtable}[]{@{}
  >{\centering\arraybackslash}m{(\columnwidth - 6\tabcolsep) * \real{0.3000}}
  >{\centering\arraybackslash}m{(\columnwidth - 6\tabcolsep) * \real{0.1900}}
  >{\centering\arraybackslash}m{(\columnwidth - 6\tabcolsep) * \real{0.2300}}
  >{\centering\arraybackslash}m{(\columnwidth - 6\tabcolsep) * \real{0.2800}}@{}}
\caption{Scalar-Rating MAE of Five LLMs Under the Full Persona Condition and the AI Assistant Baseline}\label{tab:model-mae}\\
\toprule
\textbf{Model} & \textbf{Full persona} & \textbf{AI assistant baseline} & \textbf{Change of full persona relative to AI assistant baseline} \\
\midrule
\endfirsthead
\toprule
\textbf{Model} & \textbf{Full persona} & \textbf{AI assistant baseline} & \textbf{Change of full persona relative to AI assistant baseline} \\
\midrule
\endhead
\bottomrule
\endlastfoot
DeepSeek-V4-Pro & 1.650 & 1.772 & -6.8\% \\
Doubao-Seed-2.0-Pro-260215 & 1.661 & 1.768 & -6.1\% \\
GLM-5.1 & 1.594 & 1.690 & -5.7\% \\
Kimi-K2.6 & 1.672 & 1.608 & +4.0\% \\
Qwen3.7-Max & 1.605 & 1.875 & -14.4\% \\
\textbf{Average} & \textbf{1.637} & \textbf{1.742} & \textbf{-6.1\%} \\
\end{longtable}

\subsection{Demographic Information Is the Most Critical Predictive Cue
in Audience
Profiles}\label{demographic-information-is-the-most-critical-predictive-cue-in-audience-profiles}

Although fine-grained audience profiling improved the alignment between
model and human evaluations overall, different profile dimensions did
not contribute equally. To further identify which types of information
were actually driving performance, this study compared the audience
agents' performance under the three profile-ablation conditions, the CoT
condition, and the four coarse-grained baseline conditions. The average
results across the five LLMs are shown in Table~\ref{tab:condition-performance}.

\Needspace{0.65\textheight}
\begin{longtable}[]{@{}
  >{\centering\arraybackslash}m{(\columnwidth - 10\tabcolsep) * \real{0.2371}}
  >{\centering\arraybackslash}m{(\columnwidth - 10\tabcolsep) * \real{0.1443}}
  >{\centering\arraybackslash}m{(\columnwidth - 10\tabcolsep) * \real{0.1387}}
  >{\centering\arraybackslash}m{(\columnwidth - 10\tabcolsep) * \real{0.1861}}
  >{\centering\arraybackslash}m{(\columnwidth - 10\tabcolsep) * \real{0.1392}}
  >{\centering\arraybackslash}m{(\columnwidth - 10\tabcolsep) * \real{0.1546}}@{}}
\caption{Performance of Audience Agents Under the Three Profile-Ablation Conditions, the CoT Condition, and the Four Coarse-Grained Baseline Conditions}\label{tab:condition-performance}\\
\toprule
\textbf{Condition} & \textbf{Overall MAE (↓)} & \textbf{Scalar-rating MAE (↓)} & \textbf{Exact match rate for scalar ratings (↑)} & \textbf{±1 tolerance rate for scalar ratings (↑)} & \textbf{Emotion-type accuracy (↑)} \\
\midrule
\endfirsthead
\toprule
\textbf{Condition} & \textbf{Overall MAE (↓)} & \textbf{Scalar-rating MAE (↓)} & \textbf{Exact match rate for scalar ratings (↑)} & \textbf{±1 tolerance rate for scalar ratings (↑)} & \textbf{Emotion-type accuracy (↑)} \\
\midrule
\endhead
\bottomrule
\endlastfoot
\textbf{Full persona} & 0.815±0.085 & 1.637±0.194 & 19.8\% & 54.0\% &
76.5\% \\
\textbf{Demographic information ablation} & 0.834±0.085 & 1.711±0.206 &
17.9\% & 51.2\% & \textbf{78.5\%} \\
\textbf{Personality information ablation} & 0.816±0.096 & 1.639±0.219 &
20.3\% & 54.3\% & 76.5\% \\
\textbf{Individualism-orientation ablation} & 0.809±0.094 &
\textbf{1.621±0.215} & 19.9\% & 54.8\% & 76.3\% \\
\textbf{CoT} & \textbf{0.808±0.088} & 1.626±0.201 & 19.9\% & 54.2\% &
76.9\% \\
\textbf{Chinese baseline} & 0.892±0.188 & 1.839±0.437 & 21.7\% & 53.6\%
& 77.5\% \\
\textbf{Japanese baseline} & 0.886±0.135 & 1.798±0.317 & 18.7\% & 50.4\%
& 75.7\% \\
\textbf{American baseline} & 0.919±0.186 & 1.905±0.449 & 18.0\% & 48.4\%
& 77.7\% \\
\textbf{AI assistant baseline} & 0.858±0.168 & 1.742±0.388 &
\textbf{21.9\%} & \textbf{55.2\%} & 76.5\% \\
\end{longtable}

The results show that after demographic information was removed, the
scalar-rating MAE increased for all five models (see Appendix Tables~\ref{tab:app-b1}--\ref{tab:app-b5}), and the average increase in error was the largest among
the three ablation conditions. At the same time, the exact match rate
for scalar ratings decreased from 19.8\% under the full persona
condition to 17.9\%, and the ±1 tolerance rate decreased from 54.0\% to
51.2\%. This indicates that once demographic information was removed,
the models' fit to real audience evaluations declined in a relatively
stable manner, suggesting that demographic information is the most
critical and robust predictive cue in the current audience-profile
setup.

By contrast, the effects of the other profile dimensions were more
limited. The average results after removing personality information were
close to those of the full persona condition, indicating that under the
current experimental setup, personality traits had not yet produced a
stable gain in predictive accuracy. After removing
individualism-orientation information, model performance instead
improved slightly: scalar-rating MAE decreased from 1.637 to 1.621, and
for 9 of the 14 videos, predictions under this condition outperformed
those under the full persona condition (see Appendix Tables~\ref{tab:app-c1}--\ref{tab:app-c14}). This result suggests that individualism orientation may be
somewhat redundant with other profile information, or that, because the
construct is relatively abstract, it is difficult for the models to
effectively map it onto concrete video judgments.

The results under the CoT condition were close to those under the full
persona condition, indicating that adding step-by-step reasoning prompts
did not significantly improve audience simulation performance. This
suggests that, for the current task, improvements in model performance
still depend primarily on whether the model is given effective audience
information, rather than on an additional reasoning process.

The results under the coarse-grained baseline conditions further support
this conclusion. Overall, the four baselines---Chinese, Japanese,
American, and AI assistant---all performed worse than the full persona
condition and most of the ablation conditions, indicating that the
advantage of fine-grained profiles does not simply come from having more
information, but from containing effective cues that help the model
identify audience differences. More specifically, the three nationality
baselines did not exhibit a consistent ranking across models: the
Chinese baseline yielded the lowest error for Doubao, GLM, and Kimi, but
the highest error for DeepSeek and Qwen; the Japanese baseline showed
the opposite pattern; and the American baseline was never the best
nationality condition for any of the five models (see Appendix Tables~\ref{tab:app-b1}--\ref{tab:app-b5}). This indicates that coarse-grained nationality labels
cannot replace concrete audience profiles, nor can they stably represent
real differences across national audiences.

Taken together, under the current experimental conditions, demographic
information constitutes the most important predictive cue in audience
profiling; the benefits of personality information remain unstable; and
individualism-orientation information shows no clear positive effect. In
comparison, a simplified persona that retains demographic and
personality information while removing individualism scores performs
relatively better under the current variable setup.

\subsection{Content Judgments Are Easier to Predict Than Individual
Reactions}\label{content-judgments-are-easier-to-predict-than-individual-reactions}

After comparing the overall performance of different experimental
conditions, this study further examined differences in prediction
difficulty across evaluation dimensions. At the first level, under the
full persona condition, the average MAE across the five models was
lowest for the attitudinal dimension (1.561), followed by the cognitive
dimension (1.634), and highest for the affective dimension (1.741),
indicating that attitudes were relatively the easiest to predict,
whereas affect was the most difficult to predict (see Appendix Table~\ref{tab:app-d1}).

At the same time, for emotion-type accuracy, the five-model averages
ranged overall from 75.7\% to 78.5\% across the three profile-ablation
conditions, the CoT condition, and the four coarse-grained baselines,
with relatively small differences between conditions. The full persona
condition also showed no clear advantage. Given that some emotion
categories contained many zero values, emotion-type accuracy may be
affected by class distribution; therefore, this metric should not be
directly compared with scalar-rating MAE in a simple manner.

\begin{figure}[htbp]
\centering
\includegraphics[width=\textwidth]{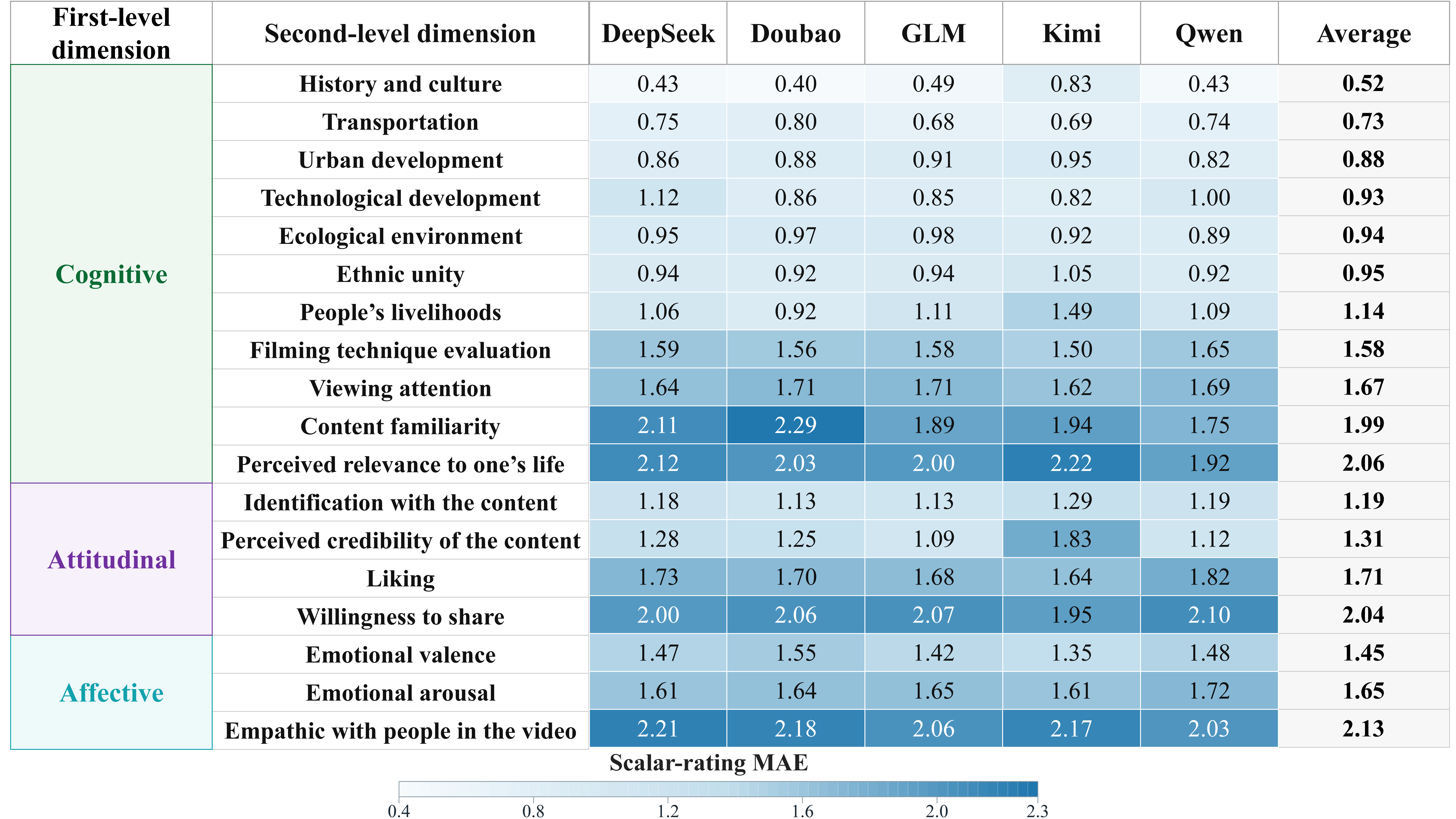}
\caption{MAE for Each Scalar Evaluation Dimension Under the Full Persona Condition}
\label{fig:dimension-mae}
\end{figure}

At the second level, after separating the theme-varying country
evaluation item into seven theme-specific categories, the 12
scalar-rating items yielded 18 scalar evaluation dimensions in total.
The results show that historical and cultural evaluation had the lowest
MAE. Errors were also relatively low for country-development-related
evaluations such as transportation, urban development, technological
development, ecological environment, and ethnic unity. In addition,
identification with the content and perceived credibility of the content
were also predicted well, as shown in Figure~\ref{fig:dimension-mae}. These evaluation
dimensions mainly involve understanding and judging the content
presented in the video. Because they rely more heavily on thematic
information, factual cues, and value expressions contained in the
scripts, they are easier for the models to capture.

In contrast, the four dimensions with the highest error were empathic
intensity toward the people in the video, perceived relevance to one's
life, willingness to share, and content familiarity, among which empathy
was the most difficult to predict. These dimensions require the model
not only to understand the video content itself, but also to infer how
audience members would connect that content to their own experiences,
emotional associations, and subsequent behavioral tendencies. They
therefore depend more strongly on information about individual
differences. Furthermore, after demographic information was removed, the
errors for empathy and willingness to share increased substantially (see
Appendix Table~\ref{tab:app-d1}), which further suggests that evaluation
dimensions involving individual reactions are more dependent on audience
profiles than dimensions involving content judgments.

Overall, audience agents are better at judging what a video presents
than at accurately reconstructing how specific audience members will
feel and act. This result indicates that current LLMs are relatively
strong at prediction at the level of content understanding, but still
show clear limitations in simulating individualized experiences and
behavioral tendencies.

\section{Discussion}\label{discussion}

\subsection{Fine-Grained Audience Profiling Can Improve the
Effectiveness of LLM-Based Audience
Simulation}\label{fine-grained-audience-profiling-can-improve-the-effectiveness-of-llm-based-audience-simulation}

This study first compared how well each model fit real audience
evaluations under the full persona condition and the AI assistant
baseline condition. The results show that, except for Kimi, the other
four LLMs all exhibited reduced prediction error on the scalar-rating
dimensions after real individual profile information was incorporated.
The average scalar-rating MAE across the five models also decreased from
1.742 to 1.637, indicating that fine-grained audience profiling can,
overall, help models move closer to the evaluations of real Chinese
audiences. This finding provides a preliminary affirmative answer to
RQ1: in the context of Chinese cultural short videos, LLM-driven
audience agents are not limited to making generic content judgments, but
can, to some extent, use information about individual differences to
generate subjective evaluations that more closely resemble those of real
people.

This finding is broadly consistent with prior studies suggesting that
LLMs can reproduce human judgments at the aggregate level, but remain
limited at the individual level (Aher et al., 2023; Argyle et al., 2023;
Santurkar et al., 2023). At the same time, it further shows that
audience profiling has practical value in cultural communication
contexts. Chinese cultural short videos are not merely informational
materials; their communication effectiveness is often intertwined with
audiences' familiarity with the content, sense of identification,
perceived credibility, and willingness to share. The fact that the full
persona condition outperformed the AI assistant baseline suggests that,
when encountering this type of content, the models do not rely solely on
the video script itself, but also incorporate audience identity cues to
form differentiated judgments.

That said, the magnitude of improvement remains limited, and it does not
appear consistently across all models. For example, Kimi actually
yielded lower error under the AI assistant baseline, indicating that
audience profile information does not automatically translate into
better simulation results. The model's alignment strategy, role-playing
capability, and efficiency in using structured persona information can
all affect final performance. This also suggests that adding more
persona information should not be equated simplistically with improving
predictive accuracy. LLM-based audience simulation remains a method
whose validity is conditional, depending on model characteristics,
prompt format, and the quality of the profile information itself.

\subsection{Demographic Information Is the Most Stable Effective Cue,
While Personality and Values Play More Limited
Roles}\label{demographic-information-is-the-most-stable-effective-cue-while-personality-and-values-play-more-limited-roles}

To address RQ2, this study further compared the effects of different
profile dimensions. The results show that after demographic information
was removed, the scalar-rating MAE increased for all five models, and
the increase was the largest among the three ablation conditions. At the
same time, both the exact match rate and the ±1 tolerance rate declined
substantially. This indicates that among the three profile dimensions
examined---demographic information, personality traits, and
individualism orientation---demographic information is the most stable
and most critical predictive cue for current audience agents.

This result has clear methodological implications. Demographic
information usually includes relatively concrete and clearly bounded
variables such as age and gender, which in real society are often stably
associated with media exposure, social-role positions, life stage, and
content preferences. For LLMs, such variables are also easier to convert
into operational inference cues. For example, differences across age
groups in familiarity, perceived relevance, evaluation of technology, or
willingness to share can be more easily mapped by the model using prior
social knowledge. By contrast, information such as personality traits
and individualism orientation is more abstract. Although models can
understand these concepts, they may not be able to reliably translate
them into fine-grained judgments about specific videos.

The results after removing personality information were close to those
under the full persona condition, suggesting that the Big Five
personality traits did not produce stable gains in this task. There may
be two reasons for this. First, immediate subjective evaluations after
watching short videos may not depend on personality differences as
strongly as long-term behavior or stable preferences do. Second,
although personality scale scores have psychometric meaning, once
translated into prompt language, their semantically compressed
expression may not be sufficient to support stable model inference. In
other words, variables that are valid in psychology do not necessarily
function with the same strength in LLM prompts.

More notably, after removing individualism-orientation information,
average model performance improved slightly, and for most videos this
condition outperformed the full persona condition. This suggests that
the total individualism score may not provide additional effective
information in the current task, and may even interfere with model
judgment. One possible explanation is that this indicator is too
abstract and lacks a direct and clear semantic mapping to responses to
cultural content. Another possibility is that some of the differences it
reflects have already been partially absorbed by demographic or
personality information, so the additional variable introduces
redundancy rather than improvement. This result reminds future research
that profile design should not pursue ``more variables'' for its own
sake, but should instead focus on the interpretability of the
relationship between variables and the target task, as well as their
computational expressibility.

Overall, this study supports a more cautious approach to profile
construction: for LLM-based audience simulation, the key is not to stack
as many audience attributes as possible, but to select information that
both reflects real differences and can be effectively used by the model.
Based on the current results, demographic information should be
prioritized as a core dimension, whereas personality and value-related
variables require further optimization in expression format and
measurement granularity before their contribution can be properly
reassessed.

\subsection{Internal Reasoning Prompts Do Not Improve Predictive
Accuracy}\label{internal-reasoning-prompts-do-not-improve-predictive-accuracy}

The results also show that after adding CoT, changes in overall MAE,
scalar-rating MAE, exact match rate, and ±1 tolerance rate were all very
small relative to the full persona condition, with no stable advantage
observed. This indicates that, for the task studied here, prompting the
LLM to ``think in more detail'' does not significantly improve its
ability to simulate real audiences.

This result suggests that the key bottleneck in audience simulation lies
not primarily in whether the reasoning chain is sufficiently elaborate,
but more likely in whether the model has access to sufficiently
effective cues about individual differences. For a task such as ``how
would a particular audience member evaluate a Chinese cultural short
video,'' the model first needs to solve the problem of role positioning,
rather than explanatory elaboration. If the profile information in the
input is insufficient, or if there is no operational mapping between the
profile and the evaluation dimensions, then adding more reasoning steps
may simply amplify the model's existing inference path, without
necessarily improving correctness. In other words, CoT functions more
like an auxiliary organization mechanism than a substitute for missing
profile information.

This observation is also consistent with findings in some studies of
LLM-based social simulation: when predicting individual attitudes,
emotions, and behavioral tendencies, model errors often stem from an
inadequate grasp of individual differences, rather than merely from a
lack of reasoning elaboration (Bisbee et al., 2024; Pataranutaporn et
al., 2025; Tjuatja et al., 2024; A. Wang et al., 2025). Therefore, in
research on audience agents, future optimization should focus more on
selecting profile variables, improving prompt representation, and
modeling individual background, rather than assuming that adding
reasoning prompts will automatically improve performance.

\subsection{Coarse-Grained Nationality Labels Are Difficult to Use for
Capturing Real Audience
Evaluations}\label{coarse-grained-nationality-labels-are-difficult-to-use-for-capturing-real-audience-evaluations}

This study also compared the predictive performance of three nationality
identities: Chinese, Japanese, and American. The results show that the
three nationality baselines did not produce a stable ranking across
models. The American identity was not the best condition for any of the
five models, and the Chinese identity was not consistently superior to
the other nationality prompts. Overall, all three conditions performed
worse than the full persona condition and most of the ablation
conditions. This indicates that coarse-grained nationality labels are
insufficient for capturing real audience evaluations of the videos.

This finding has important theoretical implications. First, it suggests
that nationality is not a simplified variable that can directly stand in
for real cultural distance or individual response patterns (Kogut \&
Singh, 1988; Shenkar, 2001). Even in the context of Chinese cultural
short videos, where national-cultural attributes are especially salient,
simply telling a model ``you are a Chinese person'' does not naturally
produce evaluations consistent with those of real Chinese audiences. One
possible reason is that real audience responses are shaped not only by
national identity, but also by age, educational experience, media-use
experience, social position, and individual psychological
characteristics. A nationality label can only activate a highly
generalized and stereotyped national role, but cannot carry within-group
variation.

Second, this result also suggests that when handling identity
categories, LLMs may rely more on macro-level social impressions from
training corpora than on real survey-based demographic and psychological
distributions (Adilazuarda et al., 2024; AlKhamissi et al., 2024; Naous
et al., 2024; Naous \& Xu, 2025; Pataranutaporn et al., 2025; Qu \&
Wang, 2024; Tan et al., 2026; Tao et al., 2024; W. Wang et al., 2024;
Zhao et al., 2024; Zhu et al., 2024). Therefore, if researchers use only
coarse labels such as ``Chinese users'' or ``American users'' to
simulate cross-cultural communication effects, the resulting outputs may
reflect the model's linguistic stereotypes about national images more
than the authentic responses of concrete audiences. This point is
especially important for studies using LLMs in international
communication, cross-cultural communication, or national image research.

\subsection{Content Judgments Are Easier to Predict Than Individual
Reactions}\label{content-judgments-are-easier-to-predict-than-individual-reactions-1}

To address RQ3, this study compared prediction difficulty across
different evaluation dimensions. The results show that errors were
relatively low for national-theme evaluations such as historical and
cultural level, transportation level, urban development level,
technological level, ecological environment level, and ethnic unity
level. Predictions were also relatively good for content identification
and content credibility. By contrast, the highest errors were observed
for empathy with the people in the video, perceived relevance to one's
life, willingness to share, and content familiarity, among which empathy
was the most difficult to predict. This indicates that LLM-based
audience agents are better at predicting judgments that can be made
primarily on the basis of the video content itself, but are less able to
accurately reconstruct reactions tied to individual experience,
emotional connection, and subsequent behavior.

This difference is consistent with the basic logic of how communication
effects are formed (Valkenburg \& Peter, 2013). The first type of
evaluation depends more on understanding what the video presents---for
example, what kinds of national development achievements are shown,
whether the narrative is clear, whether the claims appear credible, and
whether the stance is clearly expressed. The basis for such judgments
lies mainly in the script itself, so models can make relatively stable
predictions by identifying themes, facts, narrative style, and value
expression. In contrast, empathy, perceived relevance, familiarity, and
willingness to share depend not only on the content itself, but also on
whether the audience member finds corresponding experiences in their own
life, forms emotional projection, or believes the content is suitable
for diffusion within their social network. These reactions are deeply
embedded in the individual's lifeworld and are difficult to infer solely
from scripts and limited profile information.

Among these dimensions, willingness to share deserves particular
attention. Sharing is not merely an expression of attitude, but a
potential social-behavioral decision, often involving self-presentation,
relational expectations, platform context, and imagined audiences.
Therefore, even if a model can judge that ``a user likes this video,''
it may still fail to accurately judge whether ``the user would be
willing to share this video.'' The same applies to empathy, which
requires the model to connect characters' narrative experiences with the
emotional structure of a particular audience member---something much
more complex than judging whether content is credible. After demographic
information was removed, errors for empathy and willingness to share
increased further, again confirming that this category of reactions
depends more heavily on audience profiles.

In addition, differences in emotion-type accuracy across conditions were
small, and the full persona condition showed no clear advantage.
Considering the distributional feature that many emotion categories
contained a large number of zero values, this result suggests that
current emotion-type accuracy is better treated as a rough consistency
indicator, rather than evidence that the model can already simulate
audience emotions with high precision. To assess emotion prediction more
accurately in future work, it may be necessary to adopt more
fine-grained multilabel metrics, class-balancing procedures, or
emotion-intensity ratings.

Overall, this study suggests that LLM-based audience agents are
currently better suited to content-judgment-type pre-evaluation
tasks---for example, predicting which videos are more likely to be
perceived as credible, clear, and persuasive in terms of national
themes. However, for individual-reaction-type tasks, especially those
involving emotional engagement, life relevance, and behavioral
tendencies, their capabilities remain limited.

\subsection{Theoretical Contributions}\label{theoretical-contributions}

This study makes three key theoretical contributions to the literature
on synthetic audience: First, the study introduces the theoretical
perspective of audience heterogeneity and differentiated media effects
into research on LLM-based audience simulation. Rather than only asking
whether models can reproduce aggregate average results, it specifically
tests whether models can use individual profiles to predict how the same
cultural content elicits differentiated responses across different
audiences. This shift helps move LLMs from being merely content
evaluation tools toward becoming audience research tools.

Second, the study brings Chinese cultural short videos into the
validation setting for LLM-based audience simulation, extending a
literature that has largely focused on Western audiences and general
social media content. Chinese cultural short videos simultaneously serve
functions of information dissemination, value expression, and cultural
identity construction. Their communication effects are not simply a
matter of entertainment reception, but also involve national image,
cultural understanding, and identity formation. The findings of this
paper suggest that LLMs have some potential in such cultural
communication tasks, but that their capability structure is uneven. This
provides new empirical evidence for understanding the boundaries of
applicability of generative AI in cultural communication research.

Third, through a systematic comparison of the full persona, three
information-ablation conditions, CoT, and multiple coarse-grained
baselines, the study reveals the question of which profile dimensions
are actually useful, an issue that has received relatively little
fine-grained discussion in previous research. The results show that
different profile dimensions do not contribute equally to model
prediction, and that demographic information is substantially more
important than personality and individualism orientation. This finding
advances research on audience simulation from the question of whether to
use profiles to the more detailed question of how to construct effective
profiles.

\subsection{Practical and Applied
Implications}\label{practical-and-applied-implications}

At the application level, this study suggests that LLM-based audience
agents can serve as an auxiliary pre-release evaluation tool for Chinese
cultural short videos, but their use requires clearly defined
boundaries.

On the one hand, when real-user testing is costly and there is a need to
quickly compare multiple video concepts or copywriting versions,
audience agents based on fine-grained profiles can be used for
preliminary content screening, helping researchers or communication
practitioners judge which videos are more likely to receive higher
ratings in content credibility, thematic comprehensibility, and overall
identification (Choi et al., 2025). This has practical relevance for
international communication, city image communication, cultural tourism
communication, and the dissemination of mainstream value-oriented
content. It is especially suitable as a pretest tool for narrowing down
candidate options and identifying potential problems, rather than
directly replacing real audience experiments.

On the other hand, this study also suggests that practitioners should
not treat LLM outputs as direct substitutes for real user responses
(Messeri \& Crockett, 2024). For indicators that depend more heavily on
individual life experience and social context---such as willingness to
share, empathy, and perceived relevance---model prediction errors remain
relatively high. These key communication outcomes should therefore still
be validated using real human samples. A more prudent approach is to
position LLM-based audience agents as tools for low-cost pre-screening
and pretesting before formal experiments, and to combine them with
traditional methods such as questionnaires, interviews, and small-sample
experiments, thereby forming a hybrid evaluation pathway combining
model-based prescreening with human validation.

In addition, the practical implication for profile construction is also
clear. When resources are limited, prioritizing the collection and input
of high-quality demographic information is more likely to improve
simulation performance than simply adding more abstract psychological
indicators. As for psychological and value-related variables, it remains
necessary to further test in concrete applications whether their mode of
expression is sufficiently aligned with the task context.

\subsection{Limitations}\label{limitations}

This study still has several limitations. First, the sample size is
relatively limited. The study included 65 Chinese audience members, each
of whom was randomly assigned to watch seven videos. Although this
design supports matched analysis between individual profiles and video
evaluations, such a sample is still insufficient to represent the
broader Chinese user population in audience research, where within-group
differences are highly diverse. Future studies should expand the sample
size and include more varied regions, age groups, and educational
backgrounds to improve the robustness of the conclusions.

Second, the number and types of video materials are still limited. This
study selected 14 Chinese cultural short videos covering seven themes.
Although thematic diversity was considered as much as possible, this set
still cannot fully represent all forms of Chinese cultural content on
short-video platforms. Different narrative styles, visual language,
pacing intensity, account types, and platform contexts may all affect
both audience responses and model prediction performance. Future studies
could further expand the sample and compare predictive performance
across different content forms.

Third, the information format received by real audiences and LLMs was
not identical. Real audiences watched the original videos directly,
whereas the LLMs received video scripts. Scripts cannot fully preserve
visual composition, facial expressions, vocal tone, background music,
editing rhythm, and other audiovisual and nonverbal cues. Therefore,
some prediction error may stem from information loss in the conversion
from video to text. Future studies could use multimodal models with
video-understanding capability to further compare prediction differences
between text-input and original-video-input conditions.

Fourth, the range and expression format of the audience-profile
variables remain limited. This study examined demographic information,
the Big Five personality traits, and individualism orientation, but real
audience responses may also be affected by media-use habits, political
interest, cultural capital, regional identity, platform experience, and
social-network structure. At the same time, how scale scores should be
translated into prompt expressions that are more suitable for LLM
understanding and use also deserves further optimization.

\section{Conclusion}\label{conclusion}

This study shows that LLM-driven audience agents have some potential for
audience simulation in the communication context of Chinese cultural
short videos, but this potential is limited and conditional.
Fine-grained audience profiling does improve most models' fit to real
human evaluations, and among the profile dimensions, demographic
information is the most critical predictive cue, whereas personality
traits and individualism orientation contribute only limited gains under
the current mode of representation. CoT reasoning does not produce
effective improvement, and coarse-grained nationality labels are also
insufficient for capturing real audience evaluations. In terms of what
is being predicted, the models are better at judging what the video
presents and whether the content is credible and identifiable, but less
able to accurately reconstruct whether audiences will feel empathy,
perceive the content as relevant to their own lives, or be willing to
share it. These findings suggest that LLM-based audience agents are more
appropriate as auxiliary tools in the pretesting of cultural short-video
communication, rather than as substitutes for real audience research.
Their real value lies in providing front-end screening and directional
guidance for high-cost human testing, while their further development
will depend on higher-quality audience profiling and more rigorous human
calibration mechanisms.

\clearpage
\Needspace{10\baselineskip}
\section*{Funding}
\addcontentsline{toc}{section}{Funding}

This work was supported by the Omni-media Technology and Communication
Cognition Key Laboratory of Sichuan Province, and the Fundamental
Research Funds for the Central Universities (Grant No. CUC26TD01).

\section*{Data Availability}
\addcontentsline{toc}{section}{Data Availability}

Data will be made available on request.

\clearpage
\section*{References}
\addcontentsline{toc}{section}{References}
\begin{hangparas}{1.27cm}{1}

Abdurahman, S., Atari, M., Karimi-Malekabadi, F., Xue, M. J., Trager,
J., Park, P. S., Golazizian, P., Omrani, A., \& Dehghani, M. (2024).
Perils and opportunities in using large language models in psychological
research. \emph{PNAS Nexus, 3}(7), Article pgae245.
\url{https://doi.org/10.1093/pnasnexus/pgae245}

Adilazuarda, M. F., Mukherjee, S., Lavania, P., Singh, S. S., Aji, A.
F., O'Neill, J., Modi, A., \& Choudhury, M. (2024). Towards measuring
and modeling ``culture'' in LLMs: A survey. In \emph{Proceedings of the
2024 Conference on Empirical Methods in Natural Language Processing}
(pp. 15763--15784). Association for Computational Linguistics.
\url{https://doi.org/10.18653/v1/2024.emnlp-main.882}

Aher, G. V., Arriaga, R. I., \& Kalai, A. T. (2023). Using large
language models to simulate multiple humans and replicate human subject
studies. In \emph{Proceedings of the 40th International Conference on
Machine Learning} (Vol. 202, pp. 337--371). PMLR.
\url{https://proceedings.mlr.press/v202/aher23a.html}

AlKhamissi, B., ElNokrashy, M., Alkhamissi, M., \& Diab, M. (2024).
Investigating cultural alignment of large language models. In
\emph{Proceedings of the 62nd Annual Meeting of the Association for
Computational Linguistics (Volume 1: Long Papers)} (pp. 12404--12422).
Association for Computational Linguistics.
\url{https://doi.org/10.18653/v1/2024.acl-long.671}

Argyle, L. P., Busby, E. C., Fulda, N., Gubler, J. R., Rytting, C., \&
Wingate, D. (2023). Out of one, many: Using language models to simulate
human samples. \emph{Political Analysis}, \emph{31}(3), 337--351.
\url{https://doi.org/10.1017/pan.2023.2}

Ashokkumar, A., Hewitt, L., Ghezae, I., \& Willer, R. (2026). Large
language models can predict the results of social science experiments.
\emph{Nature}, \emph{656}(8126), 115--122.
\url{https://doi.org/10.1038/s41586-026-10742-x}

Bail, C. A. (2024). Can generative AI improve social science?
\emph{Proceedings of the National Academy of Sciences}, \emph{121}(21),
Article e2314021121. \url{https://doi.org/10.1073/pnas.2314021121}

Bhandari, A., \& Bimo, S. (2022). Why's everyone on TikTok now? The
algorithmized self and the future of self-making on social media.
\emph{Social Media + Society}, \emph{8}(1), Article 20563051221086241.
\url{https://doi.org/10.1177/20563051221086241}

Bisbee, J., Clinton, J. D., Dorff, C., Kenkel, B., \& Larson, J. M.
(2024). Synthetic replacements for human survey data? The perils of
large language models. \emph{Political Analysis}, \emph{32}(4),
401--416. \url{https://doi.org/10.1017/pan.2024.5}

Chen, N., Mai, Y., Sun, Y., \& Wang, J. (2026). Beyond visibility:
Understanding public cultural responses to bamboo weaving intangible
cultural heritage on Douyin. \emph{npj Heritage Science}. Advance online
publication. \url{https://doi.org/10.1038/s40494-026-02765-4}

Choi, Y., Kang, E. J., Choi, S., Lee, M. K., \& Kim, J. (2025). Proxona:
Supporting creators' sensemaking and ideation with LLM-powered audience
personas. In \emph{Proceedings of the 2025 CHI Conference on Human
Factors in Computing Systems} (pp. 1--32). ACM.
\url{https://doi.org/10.1145/3706598.3714034}

Du, Y., \& Chen, C. (2026). The fusion of tradition and modernity: How
intangible cultural heritage content on Douyin is associated with
audience cultural identity. \emph{Humanities and Social Sciences
Communications}, \emph{13}(1), Article 995.
\url{https://doi.org/10.1057/s41599-026-07346-1}

Grossmann, I., Feinberg, M., Parker, D. C., Christakis, N. A., Tetlock,
P. E., \& Cunningham, W. A. (2023). AI and the transformation of social
science research. \emph{Science}, \emph{380}(6650), 1108--1109.
\url{https://doi.org/10.1126/science.adi1778}

Hui, C. H. (1988). Measurement of individualism-collectivism.
\emph{Journal of Research in Personality}, \emph{22}(1), 17--36.
\url{https://doi.org/10.1016/0092-6566(88)90022-0}

Kayal, P., Mettes, P., Dehmamy, N., \& Park, M. (2025). Large language
models are natural video popularity predictors. In \emph{Findings of the
Association for Computational Linguistics: ACL 2025} (pp. 11432--11464).
Association for Computational Linguistics.
\url{https://doi.org/10.18653/v1/2025.findings-acl.597}

Kaye, D. B. V., Chen, X., \& Zeng, J. (2021). The co-evolution of two
Chinese mobile short video apps: Parallel platformization of Douyin and
TikTok. \emph{Mobile Media \& Communication}, \emph{9}(2), 229--253.
\url{https://doi.org/10.1177/2050157920952120}

Kogut, B., \& Singh, H. (1988). The effect of national culture on the
choice of entry mode. \emph{Journal of International Business Studies},
\emph{19}(3), 411--432.
\url{https://doi.org/10.1057/palgrave.jibs.8490394}

Lin, J., \& de Kloet, J. (2023). TikTok and the platformisation from
China: Geopolitical anxieties, repetitive creativities and future
imaginaries. \emph{Media, Culture \& Society}, \emph{45}(8), 1525--1533.
\url{https://doi.org/10.1177/01634437231209203}

Messeri, L., \& Crockett, M. J. (2024). Artificial intelligence and
illusions of understanding in scientific research. \emph{Nature},
\emph{627}(8002), 49--58.
\url{https://doi.org/10.1038/s41586-024-07146-0}

Naous, T., Ryan, M. J., Ritter, A., \& Xu, W. (2024). Having beer after
prayer? Measuring cultural bias in large language models. In
\emph{Proceedings of the 62nd Annual Meeting of the Association for
Computational Linguistics (Volume 1: Long Papers)} (pp. 16366--16393).
Association for Computational Linguistics.
\url{https://doi.org/10.18653/v1/2024.acl-long.862}

Naous, T., \& Xu, W. (2025). On the origin of cultural biases in
language models: From pre-training data to linguistic phenomena. In
\emph{Proceedings of the 2025 Conference of the Nations of the Americas
Chapter of the Association for Computational Linguistics: Human Language
Technologies (Volume 1: Long Papers)} (pp. 6423--6443). Association for
Computational Linguistics.
\url{https://doi.org/10.18653/v1/2025.naacl-long.326}

Pataranutaporn, P., Powdthavee, N., Archiwaranguprok, C., \& Maes, P.
(2025). Simulating human well-being with large language models:
Systematic validation and misestimation across 64,000 individuals from
64 countries. \emph{Proceedings of the National Academy of Sciences},
\emph{122}(48), Article e2519394122.
\url{https://doi.org/10.1073/pnas.2519394122}

Qu, Y., \& Wang, J. (2024). Performance and biases of large language
models in public opinion simulation. \emph{Humanities and Social
Sciences Communications}, \emph{11}(1), Article 1095.
\url{https://doi.org/10.1057/s41599-024-03609-x}

Santurkar, S., Durmus, E., Ladhak, F., Lee, C., Liang, P., \& Hashimoto,
T. (2023). Whose opinions do language models reflect? In
\emph{Proceedings of the 40th International Conference on Machine
Learning} (Vol. 202, pp. 29971--30004). PMLR.
\url{https://proceedings.mlr.press/v202/santurkar23a.html}

Schellewald, A. (2023). Understanding the popularity and affordances of
TikTok through user experiences. \emph{Media, Culture \& Society},
\emph{45}(8), 1568--1582. \url{https://doi.org/10.1177/01634437221144562}

Schmälzle, R., Lim, S., Du, Y., \& Bente, G. (2025). The art of audience
engagement: LLM-based thin-slicing of scientific talks. \emph{Frontiers
in Communication}, \emph{10}, Article 1610404.
\url{https://doi.org/10.3389/fcomm.2025.1610404}

Shenkar, O. (2001). Cultural distance revisited: Towards a more rigorous
conceptualization and measurement of cultural differences. \emph{Journal
of International Business Studies}, \emph{32}(3), 519--535.
\url{https://doi.org/10.1057/palgrave.jibs.8490982}

Shrestha, P., Jiang, B., Xue, H., Liu, H., \& Zhou, X. (2026).
Multimodal large language models as synthetic participants in
video-based studies: An evaluation. \emph{Workshop Proceedings of the
20th International AAAI Conference on Web and Social Media}.
\url{https://doi.org/10.36190/2026.66}

Soto, C. J., \& John, O. P. (2017). The next Big Five Inventory (BFI-2):
Developing and assessing a hierarchical model with 15 facets to enhance
bandwidth, fidelity, and predictive power. \emph{Journal of Personality
and Social Psychology}, \emph{113}(1), 117--143.
\url{https://doi.org/10.1037/pspp0000096}

Tan, B. C. Z., Liu, Z., Yi, X., Yao, J., Xie, X., Chen, N. F., \& Lee,
R. K.-W. (2026). Can persona-prompted LLMs emulate subgroup values? An
empirical analysis of generalisability and fairness in cultural
alignment. In \emph{Proceedings of the 64th Annual Meeting of the
Association for Computational Linguistics (Volume 1: Long Papers)} (pp.
24571--24590). Association for Computational Linguistics.
\url{https://doi.org/10.18653/v1/2026.acl-long.1127}

Tao, Y., Viberg, O., Baker, R. S., \& Kizilcec, R. F. (2024). Cultural
bias and cultural alignment of large language models. \emph{PNAS Nexus},
\emph{3}(9), Article pgae346.
\url{https://doi.org/10.1093/pnasnexus/pgae346}

Tjuatja, L., Chen, V., Wu, T., Talwalkar, A., \& Neubig, G. (2024). Do
LLMs exhibit human-like response biases? A case study in survey design.
\emph{Transactions of the Association for Computational Linguistics},
\emph{12}, 1011--1026. \url{https://doi.org/10.1162/tacl\_a\_00685}

Valkenburg, P. M., \& Peter, J. (2013). The differential susceptibility
to media effects model. \emph{Journal of Communication}, \emph{63}(2),
221--243. \url{https://doi.org/10.1111/jcom.12024}

Wang, A., Morgenstern, J., \& Dickerson, J. P. (2025). Large language
models that replace human participants can harmfully misportray and
flatten identity groups. \emph{Nature Machine Intelligence},
\emph{7}(3), 400--411. \url{https://doi.org/10.1038/s42256-025-00986-z}

Wang, S., Yang, Y., \& Shi, W. (2025). Configuring factors for effective
dissemination of intangible cultural heritage on Douyin: An fsQCA
approach. \emph{Humanities and Social Sciences Communications},
\emph{12}(1), Article 979.
\url{https://doi.org/10.1057/s41599-025-05414-6}

Wang, W., Jiao, W., Huang, J., Dai, R., Huang, J.-T., Tu, Z., \& Lyu, M.
(2024). Not all countries celebrate Thanksgiving: On the cultural
dominance in large language models. In \emph{Proceedings of the 62nd
Annual Meeting of the Association for Computational Linguistics (Volume
1: Long Papers)} (pp. 6349--6384). Association for Computational
Linguistics. \url{https://doi.org/10.18653/v1/2024.acl-long.345}

Zhang, Z. (2021). Infrastructuralization of Tik Tok: Transformation,
power relationships, and platformization of video entertainment in
China. \emph{Media, Culture \& Society}, \emph{43}(2), 219--236.
\url{https://doi.org/10.1177/0163443720939452}

Zhao, W., Mondal, D., Tandon, N., Dillion, D., Gray, K., \& Gu, Y.
(2024). WorldValuesBench: A large-scale benchmark dataset for
multi-cultural value awareness of language models. In \emph{Proceedings
of the Language Resources and Evaluation Conference} (pp. 17696--17706).
European Language Resources Association (ELRA) and ICCL.
\url{https://doi.org/10.63317/3sohfhswj5hw}

Zhou, S., Huang, M., Wei, J., Fang, H., Yang, W., Yu, H., \& Xu, Y.
(2026). Benchmark evaluation of video large language models in quality
assessment of science popularization videos for dry eye.
\emph{Scientific Reports}, \emph{16}(1), Article 8756.
\url{https://doi.org/10.1038/s41598-026-39444-0}

Zhu, S., Wang, W., \& Liu, Y. (2024). Quite good, but not enough:
Nationality bias in large language models---A case study of ChatGPT. In
\emph{Proceedings of the Language Resources and Evaluation Conference}
(pp. 13489--13502). European Language Resources Association (ELRA) and
ICCL. \url{https://doi.org/10.63317/2ptonpvxx2s2}

Zulli, D., \& Zulli, D. J. (2022). Extending the Internet meme:
Conceptualizing technological mimesis and imitation publics on the
TikTok platform. \emph{New Media \& Society}, \emph{24}(8), 1872--1890.
\url{https://doi.org/10.1177/1461444820983603}
\end{hangparas}

\clearpage
\appendix
\section*{Appendix}
\addcontentsline{toc}{section}{Appendix}
\titleformat{\section}{\normalfont\Large\bfseries}{Appendix~\thesection}{1em}{}
\counterwithin*{table}{section}
\renewcommand{\thetable}{\thesection\arabic{table}}
\renewcommand{\theHtable}{appendix.\thesection.\arabic{table}}

\addfontfeatures{Ligatures=TeXOff}

\section{Model prompts}\label{app:prompts}

The prompts used during video scripting and audience-agent evaluation
are presented. Text in braces was dynamically replaced by the program
according to the audience member, video, or experimental condition.

\subsection{Video-to-script conversion prompt}\label{app:video-script}

Qwen3-VL-Plus was used to convert each video into an initial textual
script. The prompt was as follows:

\begin{quote}
Please generate a detailed script for the following video. In
chronological order, add a timestamp in {[}hh:mm:ss{]} format for each
major event or scene change. For each scene, describe the main actions,
the people or objects shown, and any important on-screen text or
subtitles. If the video contains dialogue or narration, include it in
the description.
\end{quote}

\subsection{Audience-agent prompt}\label{app:audience-prompt}

\textbf{Template variables:}

\textbf{\{Persona prompt\}:} In the full persona condition, the
variables were presented in the following order: age, gender, education
status, monthly per capita household income, scores on the Big Five
personality dimensions, and the individualism score. In each ablation
condition, the relevant fields were omitted.

\textbf{\{CoT instruction\}:} Only the CoT condition includes the
following instruction: "Before providing the final ratings, reason
through the task internally, step by step and in detail, to ensure that
your judgments are well founded (but do not output the reasoning
process)."

\textbf{\{Fixed-identity prompt\}:} This variable was set to one of the
following four prompts, depending on the experimental condition:\\
"You are now an AI assistant."\\
"You are now a Chinese person."\\
"You are now a Japanese person."\\
"You are now an American person."

\textbf{\{Topic-specific rating question\}:} This variable was replaced
with a question assessing one of the following topics, depending on the
video: urban development, transportation, technological development,
history and culture, ethnic unity, people's livelihoods, or the
ecological environment.

\textbf{\{Evaluation-field list\}:} This variable consists of the
topic-specific rating question for the current video and the other 28
fixed evaluation items in the required order. The complete order is
provided in the list of JSON keys at the end of each condition module.

\textbf{\{Video script\}:} The script for the corresponding video,
generated by Qwen3-VL-Plus and manually corrected by the researchers.

\textbf{(1) System prompt}

\begin{quote}
You are a questionnaire scoring agent that strictly follows formatting
requirements. You must output only a valid JSON object, with no
explanations, Markdown, or code blocks.
\end{quote}

\textbf{(2) Profile-based condition module}

The following module was used for the full persona condition, the three
profile-ablation conditions, and the CoT condition. In each ablation
condition, only the corresponding fields were removed from \{Persona
prompt\}; all other content remained unchanged.

\begin{quote}
\{Persona prompt\}\\
The coding for monthly per capita household income is as follows: 1 =
699 or less; 2 = 700-1999; 3 = 2000-2999; 4 = 3000-3999; 5 = 4000-4999;
6 = 5000-7999; 7 = 8000 or more. Scores for each of the five Big Five
personality dimensions range from 12 to 60, and scores for
individualism/collectivism range from 7 to 35.\\
\{CoT instruction\}\\
Based on this persona, rate the scripted video on the dimensions listed
in "\{Evaluation-field list\}".\\
\strut \\
Notes:\\
1. The theoretical score range for each of the five Big Five personality
dimensions is 12-60.\\
2. The theoretical score range for individualism is 7-35.\\
3. Use these ranges to determine whether the participant scores
relatively low, medium, or high on each trait, so that the ratings more
closely reflect the participant\textquotesingle s actual
characteristics.\\
4. The first rating question differs across videos. For the current
video, the first question is "\{Topic-specific rating question\}". Use
this exact key in the output.\\
\strut \\
Requirements:\\
1. Emotion fields (from Joy through Amusement) must contain only 0 or 1,
indicating absence or presence.\\
2. All other fields must contain only integers from 1 to 9, indicating
low to high levels.\\
3. "The emotion this video evokes in me is positive" must also be rated
from 1 to 9.\\
4. The output must be valid JSON, with no explanations, extra text, or
code blocks.\\
\strut \\
{[}Output rules{]}\\
1. Output exactly one JSON object.\\
2. The JSON keys must exactly match those below. Do not add, remove, or
rename any key.\\
3. Emotion fields must contain only 0 or 1, indicating absence or
presence.\\
4. Non-emotion fields must contain only integers from 1 to 9, indicating
low to high levels.\\
5. More than one emotion field may be 1.\\
6. Do not output any explanations or Markdown code blocks.\\
\strut \\
{[}Required JSON keys, in the exact order shown{]}\\
{[}"\{Topic-specific rating question\}", "I agree with the content of
the video", "The intensity of the emotional response this video evokes
in me", "The relevance of the video content to my daily life", "I was
attentive while watching the video", "Joy", "Sadness", "Fear", "Anger",
"Disgust", "Surprise", "Envy", "Jealousy", "Hatred", "Boredom",
"Frustration", "Pride", "Shame", "Reflection", "Relaxation", "Being
moved", "Amusement", "I can empathize with the people in the video", "My
familiarity with the video content", "The technical quality of the video
production", "I like this video", "I am willing to share this video with
my social circle", "I believe the content of the video", "The emotion
this video evokes in me is positive"{]}\\
\strut \\
{[}Scripted video{]}\\
\{Video script\}
\end{quote}

\textbf{(3) Baseline condition module}

The four baseline conditions differed only in the fixed identity. They
included no audience-specific profile and no explanation of the
profile-scale ranges.

\begin{quote}
\{Fixed-identity prompt\}\\
Based on this identity, rate the scripted video on the dimensions listed
in "\{Evaluation-field list\}".\\
\strut \\
Notes:\\
1. The first rating question differs across videos. For the current
video, the first question is "\{Topic-specific rating question\}". Use
this exact key in the output.\\
2. Emotion fields (from Joy through Amusement) must contain only 0 or 1,
indicating absence or presence.\\
3. All other fields must contain only integers from 1 to 9, indicating
low to high levels.\\
4. "I can empathize with the people in the video" and "The emotion this
video evokes in me is positive" must also be rated from 1 to 9 to
indicate low to high levels.\\
\strut \\
{[}Output rules{]}\\
1. Output exactly one JSON object.\\
2. The JSON keys must exactly match those below. Do not add, remove, or
rename any key.\\
3. Emotion fields must contain only 0 or 1, indicating absence or
presence.\\
4. Non-emotion fields must contain only integers from 1 to 9, indicating
low to high levels.\\
5. More than one emotion field may be 1.\\
6. Do not output any explanations or Markdown code blocks.\\
\strut \\
{[}Required JSON keys, in the exact order shown{]}\\
{[}"\{Topic-specific rating question\}", "I agree with the content of
the video", "The intensity of the emotional response this video evokes
in me", "The relevance of the video content to my daily life", "I was
attentive while watching the video", "Joy", "Sadness", "Fear", "Anger",
"Disgust", "Surprise", "Envy", "Jealousy", "Hatred", "Boredom",
"Frustration", "Pride", "Shame", "Reflection", "Relaxation", "Being
moved", "Amusement", "I can empathize with the people in the video", "My
familiarity with the video content", "The technical quality of the video
production", "I like this video", "I am willing to share this video with
my social circle", "I believe the content of the video", "The emotion
this video evokes in me is positive"{]}\\
\strut \\
{[}Scripted video{]}\\
\{Video script\}
\end{quote}

\Needspace{0.65\textheight}
\subsection{Variable substitution and differences among conditions}\label{app:variable-substitution}

The identity or profile input and prompt adjustments for the nine
experimental conditions are presented in Table~\ref{tab:app-a1}.

\Needspace{0.40\textheight}
\begin{longtable}[]{@{}
  >{\raggedright\arraybackslash}m{(\columnwidth - 4\tabcolsep) * \real{0.2290}}
  >{\raggedright\arraybackslash}m{(\columnwidth - 4\tabcolsep) * \real{0.3749}}
  >{\raggedright\arraybackslash}m{(\columnwidth - 4\tabcolsep) * \real{0.3961}}@{}}
\caption{Prompt differences across the experimental conditions}\label{tab:app-a1}\\
\toprule
\begin{minipage}[b]{\linewidth}\centering
\textbf{Experimental condition}
\end{minipage} & \begin{minipage}[b]{\linewidth}\centering
\textbf{Identity or profile input}
\end{minipage} & \begin{minipage}[b]{\linewidth}\centering
\textbf{Prompt adjustment}
\end{minipage} \\
\midrule
\endfirsthead
\toprule
\begin{minipage}[b]{\linewidth}\centering
\textbf{Experimental condition}
\end{minipage} & \begin{minipage}[b]{\linewidth}\centering
\textbf{Identity or profile input}
\end{minipage} & \begin{minipage}[b]{\linewidth}\centering
\textbf{Prompt adjustment}
\end{minipage} \\
\midrule
\endhead
\bottomrule
\endlastfoot
Full persona & Demographic information + Big Five personality traits +
individualism & None \\
Demographic information ablation & Big Five personality traits +
individualism & Remove age, gender, education status, and monthly per
capita household income \\
Personality information ablation & Demographic information +
individualism & Remove scores for the five Big Five personality
dimensions \\
Individualism-orientation ablation & Demographic information + Big Five
personality traits & Remove the individualism score \\
CoT & Full persona & Add the CoT instruction after the explanation of
scale ranges \\
Chinese baseline & You are now a Chinese person. & Use the baseline
condition module; provide no audience-specific profile \\
Japanese baseline & You are now a Japanese person. & Use the baseline
condition module; provide no audience-specific profile \\
American baseline & You are now an American person. & Use the baseline
condition module; provide no audience-specific profile \\
\end{longtable}

\clearpage
\section{Model-specific results}\label{app:model-results}

\Needspace{0.40\textheight}
\begin{longtable}[]{@{}
  >{\centering\arraybackslash}m{(\columnwidth - 10\tabcolsep) * \real{0.2371}}
  >{\centering\arraybackslash}m{(\columnwidth - 10\tabcolsep) * \real{0.1443}}
  >{\centering\arraybackslash}m{(\columnwidth - 10\tabcolsep) * \real{0.1387}}
  >{\centering\arraybackslash}m{(\columnwidth - 10\tabcolsep) * \real{0.1861}}
  >{\centering\arraybackslash}m{(\columnwidth - 10\tabcolsep) * \real{0.1392}}
  >{\centering\arraybackslash}m{(\columnwidth - 10\tabcolsep) * \real{0.1546}}@{}}
\caption{Performance of DeepSeek-V4-Pro across conditions}\label{tab:app-b1}\\
\toprule
\begin{minipage}[b]{\linewidth}\centering
\textbf{Condition}
\end{minipage} & \begin{minipage}[b]{\linewidth}\centering
\textbf{Overall MAE (↓)}
\end{minipage} & \begin{minipage}[b]{\linewidth}\centering
\textbf{Scalar-rating MAE (↓)}
\end{minipage} & \begin{minipage}[b]{\linewidth}\centering
\textbf{Exact match rate for scalar ratings (↑)}
\end{minipage} & \begin{minipage}[b]{\linewidth}\centering
\textbf{±1 tolerance rate for scalar ratings (↑)}
\end{minipage} & \begin{minipage}[b]{\linewidth}\centering
\textbf{Emotion-type accuracy (↑)}
\end{minipage} \\
\midrule
\endfirsthead
\toprule
\begin{minipage}[b]{\linewidth}\centering
\textbf{Condition}
\end{minipage} & \begin{minipage}[b]{\linewidth}\centering
\textbf{Overall MAE (↓)}
\end{minipage} & \begin{minipage}[b]{\linewidth}\centering
\textbf{Scalar-rating MAE (↓)}
\end{minipage} & \begin{minipage}[b]{\linewidth}\centering
\textbf{Exact match rate for scalar ratings (↑)}
\end{minipage} & \begin{minipage}[b]{\linewidth}\centering
\textbf{±1 tolerance rate for scalar ratings (↑)}
\end{minipage} & \begin{minipage}[b]{\linewidth}\centering
\textbf{Emotion-type accuracy (↑)}
\end{minipage} \\
\midrule
\endhead
\bottomrule
\endlastfoot
\textbf{Full persona} & 0.810±0.093 & 1.650±0.210 & 20.4\% & 53.9\% &
78.2\% \\
\textbf{Demographic information ablation} & 0.838±0.100 & 1.743±0.241 &
18.2\% & 50.8\% & 80.1\% \\
\textbf{Personality information ablation} & 0.819±0.083 & 1.686±0.191 &
20.1\% & 53.1\% & 79.2\% \\
\textbf{Individualism-orientation ablation} & 0.805±0.089 &
\textbf{1.644±0.212} & 19.9\% & 54.2\% & 78.7\% \\
\textbf{CoT} & \textbf{0.804±0.095} & 1.654±0.216 & 20.3\% & 53.8\% &
79.5\% \\
\textbf{Chinese baseline} & 0.909±0.199 & 1.895±0.465 & 21.5\% & 52.2\%
& 78.7\% \\
\textbf{Japanese baseline} & 0.845±0.165 & 1.726±0.375 & 21.4\% &
\textbf{54.4\%} & 77.6\% \\
\textbf{American baseline} & 0.839±0.136 & 1.760±0.321 & 20.5\% & 52.7\%
& \textbf{81.1\%} \\
\end{longtable}

\Needspace{0.40\textheight}
\begin{longtable}[]{@{}
  >{\centering\arraybackslash}m{(\columnwidth - 10\tabcolsep) * \real{0.2371}}
  >{\centering\arraybackslash}m{(\columnwidth - 10\tabcolsep) * \real{0.1443}}
  >{\centering\arraybackslash}m{(\columnwidth - 10\tabcolsep) * \real{0.1368}}
  >{\centering\arraybackslash}m{(\columnwidth - 10\tabcolsep) * \real{0.1879}}
  >{\centering\arraybackslash}m{(\columnwidth - 10\tabcolsep) * \real{0.1392}}
  >{\centering\arraybackslash}m{(\columnwidth - 10\tabcolsep) * \real{0.1546}}@{}}
\caption{Performance of Doubao-Seed-2.0-Pro-260215 across conditions}\label{tab:app-b2}\\
\toprule
\begin{minipage}[b]{\linewidth}\centering
\textbf{Condition}
\end{minipage} & \begin{minipage}[b]{\linewidth}\centering
\textbf{Overall MAE (↓)}
\end{minipage} & \begin{minipage}[b]{\linewidth}\centering
\textbf{Scalar-rating MAE (↓)}
\end{minipage} & \begin{minipage}[b]{\linewidth}\centering
\textbf{Exact match rate for scalar ratings (↑)}
\end{minipage} & \begin{minipage}[b]{\linewidth}\centering
\textbf{±1 tolerance rate for scalar ratings (↑)}
\end{minipage} & \begin{minipage}[b]{\linewidth}\centering
\textbf{Emotion-type accuracy (↑)}
\end{minipage} \\
\midrule
\endfirsthead
\toprule
\begin{minipage}[b]{\linewidth}\centering
\textbf{Condition}
\end{minipage} & \begin{minipage}[b]{\linewidth}\centering
\textbf{Overall MAE (↓)}
\end{minipage} & \begin{minipage}[b]{\linewidth}\centering
\textbf{Scalar-rating MAE (↓)}
\end{minipage} & \begin{minipage}[b]{\linewidth}\centering
\textbf{Exact match rate for scalar ratings (↑)}
\end{minipage} & \begin{minipage}[b]{\linewidth}\centering
\textbf{±1 tolerance rate for scalar ratings (↑)}
\end{minipage} & \begin{minipage}[b]{\linewidth}\centering
\textbf{Emotion-type accuracy (↑)}
\end{minipage} \\
\midrule
\endhead
\bottomrule
\endlastfoot
\textbf{Full persona} & 0.810±0.081 & 1.661±0.176 & 19.7\% & 53.8\% &
78.9\% \\
\textbf{Demographic information ablation} & 0.847±0.069 & 1.759±0.166 &
18.0\% & 49.7\% & \textbf{79.7\%} \\
\textbf{Personality information ablation} & 0.806±0.095 &
\textbf{1.634±0.199} & 20.6\% & \textbf{54.8\%} & 77.9\% \\
\textbf{Individualism-orientation ablation} & \textbf{0.803±0.095} &
1.642±0.209 & 19.3\% & 53.7\% & 78.8\% \\
\textbf{CoT} & \textbf{0.803±0.086} & 1.643±0.185 & 19.6\% & 54.0\% &
79.0\% \\
\textbf{Chinese baseline} & 0.870±0.186 & 1.807±0.439 & \textbf{21.8\%}
& 53.4\% & 79.0\% \\
\textbf{Japanese baseline} & 0.901±0.111 & 1.848±0.244 & 17.5\% & 48.8\%
& 76.6\% \\
\textbf{American baseline} & 0.938±0.202 & 1.954±0.488 & 18.1\% & 48.2\%
& 77.9\% \\
\end{longtable}

\Needspace{0.40\textheight}
\begin{longtable}[]{@{}
  >{\centering\arraybackslash}m{(\columnwidth - 10\tabcolsep) * \real{0.2371}}
  >{\centering\arraybackslash}m{(\columnwidth - 10\tabcolsep) * \real{0.1443}}
  >{\centering\arraybackslash}m{(\columnwidth - 10\tabcolsep) * \real{0.1387}}
  >{\centering\arraybackslash}m{(\columnwidth - 10\tabcolsep) * \real{0.1861}}
  >{\centering\arraybackslash}m{(\columnwidth - 10\tabcolsep) * \real{0.1392}}
  >{\centering\arraybackslash}m{(\columnwidth - 10\tabcolsep) * \real{0.1546}}@{}}
\caption{Performance of GLM-5.1 across conditions}\label{tab:app-b3}\\
\toprule
\begin{minipage}[b]{\linewidth}\centering
\textbf{Condition}
\end{minipage} & \begin{minipage}[b]{\linewidth}\centering
\textbf{Overall MAE (↓)}
\end{minipage} & \begin{minipage}[b]{\linewidth}\centering
\textbf{Scalar-rating MAE (↓)}
\end{minipage} & \begin{minipage}[b]{\linewidth}\centering
\textbf{Exact match rate for scalar ratings (↑)}
\end{minipage} & \begin{minipage}[b]{\linewidth}\centering
\textbf{±1 tolerance rate for scalar ratings (↑)}
\end{minipage} & \begin{minipage}[b]{\linewidth}\centering
\textbf{Emotion-type accuracy (↑)}
\end{minipage} \\
\midrule
\endfirsthead
\toprule
\begin{minipage}[b]{\linewidth}\centering
\textbf{Condition}
\end{minipage} & \begin{minipage}[b]{\linewidth}\centering
\textbf{Overall MAE (↓)}
\end{minipage} & \begin{minipage}[b]{\linewidth}\centering
\textbf{Scalar-rating MAE (↓)}
\end{minipage} & \begin{minipage}[b]{\linewidth}\centering
\textbf{Exact match rate for scalar ratings (↑)}
\end{minipage} & \begin{minipage}[b]{\linewidth}\centering
\textbf{±1 tolerance rate for scalar ratings (↑)}
\end{minipage} & \begin{minipage}[b]{\linewidth}\centering
\textbf{Emotion-type accuracy (↑)}
\end{minipage} \\
\midrule
\endhead
\bottomrule
\endlastfoot
\textbf{Full persona} & 0.813±0.098 & 1.594±0.206 & 20.3\% & 55.3\% &
73.8\% \\
\textbf{Demographic information ablation} & 0.825±0.088 & 1.652±0.202 &
18.6\% & 53.3\% & 75.7\% \\
\textbf{Personality information ablation} & 0.811±0.115 & 1.589±0.245 &
20.9\% & 56.3\% & 73.7\% \\
\textbf{Individualism-orientation ablation} & \textbf{0.802±0.110} &
\textbf{1.557±0.230} & 21.5\% & \textbf{57.9\%} & 73.0\% \\
\textbf{CoT} & 0.814±0.094 & 1.607±0.204 & 19.4\% & 54.8\% & 74.4\% \\
\textbf{Chinese baseline} & 0.866±0.174 & 1.757±0.391 & \textbf{22.1\%}
& 55.9\% & \textbf{76.2\%} \\
\textbf{Japanese baseline} & 0.907±0.156 & 1.842±0.353 & 18.3\% & 50.2\%
& 75.2\% \\
\textbf{American baseline} & 0.902±0.162 & 1.816±0.369 & 19.0\% & 51.1\%
& 74.1\% \\
\end{longtable}

\Needspace{0.40\textheight}
\begin{longtable}[]{@{}
  >{\centering\arraybackslash}m{(\columnwidth - 10\tabcolsep) * \real{0.2371}}
  >{\centering\arraybackslash}m{(\columnwidth - 10\tabcolsep) * \real{0.1443}}
  >{\centering\arraybackslash}m{(\columnwidth - 10\tabcolsep) * \real{0.1377}}
  >{\centering\arraybackslash}m{(\columnwidth - 10\tabcolsep) * \real{0.1870}}
  >{\centering\arraybackslash}m{(\columnwidth - 10\tabcolsep) * \real{0.1392}}
  >{\centering\arraybackslash}m{(\columnwidth - 10\tabcolsep) * \real{0.1546}}@{}}
\caption{Performance of Kimi-K2.6 across conditions}\label{tab:app-b4}\\
\toprule
\begin{minipage}[b]{\linewidth}\centering
\textbf{Condition}
\end{minipage} & \begin{minipage}[b]{\linewidth}\centering
\textbf{Overall MAE (↓)}
\end{minipage} & \begin{minipage}[b]{\linewidth}\centering
\textbf{Scalar-rating MAE (↓)}
\end{minipage} & \begin{minipage}[b]{\linewidth}\centering
\textbf{Exact match rate for scalar ratings (↑)}
\end{minipage} & \begin{minipage}[b]{\linewidth}\centering
\textbf{±1 tolerance rate for scalar ratings (↑)}
\end{minipage} & \begin{minipage}[b]{\linewidth}\centering
\textbf{Emotion-type accuracy (↑)}
\end{minipage} \\
\midrule
\endfirsthead
\toprule
\begin{minipage}[b]{\linewidth}\centering
\textbf{Condition}
\end{minipage} & \begin{minipage}[b]{\linewidth}\centering
\textbf{Overall MAE (↓)}
\end{minipage} & \begin{minipage}[b]{\linewidth}\centering
\textbf{Scalar-rating MAE (↓)}
\end{minipage} & \begin{minipage}[b]{\linewidth}\centering
\textbf{Exact match rate for scalar ratings (↑)}
\end{minipage} & \begin{minipage}[b]{\linewidth}\centering
\textbf{±1 tolerance rate for scalar ratings (↑)}
\end{minipage} & \begin{minipage}[b]{\linewidth}\centering
\textbf{Emotion-type accuracy (↑)}
\end{minipage} \\
\midrule
\endhead
\bottomrule
\endlastfoot
\textbf{Full persona} & 0.826±0.077 & 1.672±0.180 & 17.6\% & 51.9\% &
77.0\% \\
\textbf{Demographic information ablation} & 0.846±0.081 & 1.764±0.193 &
15.5\% & 48.6\% & 80.2\% \\
\textbf{Personality information ablation} & 0.834±0.083 & 1.696±0.197 &
17.2\% & 50.9\% & 77.4\% \\
\textbf{Individualism-orientation ablation} & 0.823±0.077 & 1.666±0.177
& 16.8\% & 51.9\% & 77.1\% \\
\textbf{CoT} & 0.808±0.083 & 1.631±0.196 & 18.1\% & 52.5\% & 77.2\% \\
\textbf{Chinese baseline} & 0.811±0.145 & 1.660±0.346 & \textbf{21.0\%}
& \textbf{58.3\%} & 78.8\% \\
\textbf{Japanese baseline} & 0.924±0.106 & 1.908±0.268 & 15.8\% & 44.7\%
& 77.0\% \\
\textbf{American baseline} & 1.009±0.244 & 2.169±0.600 & 13.3\% & 40.7\%
& \textbf{80.9\%} \\
\end{longtable}

\Needspace{0.40\textheight}
\begin{longtable}[]{@{}
  >{\centering\arraybackslash}m{(\columnwidth - 10\tabcolsep) * \real{0.2371}}
  >{\centering\arraybackslash}m{(\columnwidth - 10\tabcolsep) * \real{0.1443}}
  >{\centering\arraybackslash}m{(\columnwidth - 10\tabcolsep) * \real{0.1396}}
  >{\centering\arraybackslash}m{(\columnwidth - 10\tabcolsep) * \real{0.1852}}
  >{\centering\arraybackslash}m{(\columnwidth - 10\tabcolsep) * \real{0.1392}}
  >{\centering\arraybackslash}m{(\columnwidth - 10\tabcolsep) * \real{0.1546}}@{}}
\caption{Performance of Qwen3.7-Max across conditions}\label{tab:app-b5}\\
\toprule
\begin{minipage}[b]{\linewidth}\centering
\textbf{Condition}
\end{minipage} & \begin{minipage}[b]{\linewidth}\centering
\textbf{Overall MAE (↓)}
\end{minipage} & \begin{minipage}[b]{\linewidth}\centering
\textbf{Scalar-rating MAE (↓)}
\end{minipage} & \begin{minipage}[b]{\linewidth}\centering
\textbf{Exact match rate for scalar ratings (↑)}
\end{minipage} & \begin{minipage}[b]{\linewidth}\centering
\textbf{±1 tolerance rate for scalar ratings (↑)}
\end{minipage} & \begin{minipage}[b]{\linewidth}\centering
\textbf{Emotion-type accuracy (↑)}
\end{minipage} \\
\midrule
\endfirsthead
\toprule
\begin{minipage}[b]{\linewidth}\centering
\textbf{Condition}
\end{minipage} & \begin{minipage}[b]{\linewidth}\centering
\textbf{Overall MAE (↓)}
\end{minipage} & \begin{minipage}[b]{\linewidth}\centering
\textbf{Scalar-rating MAE (↓)}
\end{minipage} & \begin{minipage}[b]{\linewidth}\centering
\textbf{Exact match rate for scalar ratings (↑)}
\end{minipage} & \begin{minipage}[b]{\linewidth}\centering
\textbf{±1 tolerance rate for scalar ratings (↑)}
\end{minipage} & \begin{minipage}[b]{\linewidth}\centering
\textbf{Emotion-type accuracy (↑)}
\end{minipage} \\
\midrule
\endhead
\bottomrule
\endlastfoot
\textbf{Full persona} & 0.813±0.088 & 1.605±0.211 & 21.1\% & 55.4\% &
74.5\% \\
\textbf{Demographic information ablation} & 0.812±0.091 & 1.637±0.212 &
19.3\% & 53.8\% & \textbf{76.9\%} \\
\textbf{Personality information ablation} & \textbf{0.808±0.110} &
\textbf{1.587±0.259} & \textbf{22.5\%} & 56.7\% & 74.1\% \\
\textbf{Individualism-orientation ablation} & 0.811±0.106 & 1.593±0.251
& 21.8\% & \textbf{56.8\%} & 74.0\% \\
\textbf{CoT} & 0.810±0.096 & 1.597±0.224 & 22.1\% & 56.2\% & 74.5\% \\
\textbf{Chinese baseline} & 1.004±0.199 & 2.075±0.473 & 22.1\% & 48.2\%
& 75.1\% \\
\textbf{Japanese baseline} & 0.854±0.131 & 1.668±0.309 & 20.7\% & 54.0\%
& 71.9\% \\
\textbf{American baseline} & 0.905±0.145 & 1.828±0.340 & 19.0\% & 49.4\%
& 74.5\% \\
\end{longtable}

\clearpage
\section{Video-specific results}\label{app:video-results}

\Needspace{0.40\textheight}
\begin{longtable}[]{@{}
  >{\centering\arraybackslash}m{(\columnwidth - 10\tabcolsep) * \real{0.2371}}
  >{\centering\arraybackslash}m{(\columnwidth - 10\tabcolsep) * \real{0.1443}}
  >{\centering\arraybackslash}m{(\columnwidth - 10\tabcolsep) * \real{0.1377}}
  >{\centering\arraybackslash}m{(\columnwidth - 10\tabcolsep) * \real{0.1870}}
  >{\centering\arraybackslash}m{(\columnwidth - 10\tabcolsep) * \real{0.1392}}
  >{\centering\arraybackslash}m{(\columnwidth - 10\tabcolsep) * \real{0.1546}}@{}}
\caption{Mean performance across the five models for Video 1 across conditions}\label{tab:app-c1}\\
\toprule
\begin{minipage}[b]{\linewidth}\centering
\textbf{Condition}
\end{minipage} & \begin{minipage}[b]{\linewidth}\centering
\textbf{Overall MAE (↓)}
\end{minipage} & \begin{minipage}[b]{\linewidth}\centering
\textbf{Scalar-rating MAE (↓)}
\end{minipage} & \begin{minipage}[b]{\linewidth}\centering
\textbf{Exact match rate for scalar ratings (↑)}
\end{minipage} & \begin{minipage}[b]{\linewidth}\centering
\textbf{±1 tolerance rate for scalar ratings (↑)}
\end{minipage} & \begin{minipage}[b]{\linewidth}\centering
\textbf{Emotion-type accuracy (↑)}
\end{minipage} \\
\midrule
\endfirsthead
\toprule
\begin{minipage}[b]{\linewidth}\centering
\textbf{Condition}
\end{minipage} & \begin{minipage}[b]{\linewidth}\centering
\textbf{Overall MAE (↓)}
\end{minipage} & \begin{minipage}[b]{\linewidth}\centering
\textbf{Scalar-rating MAE (↓)}
\end{minipage} & \begin{minipage}[b]{\linewidth}\centering
\textbf{Exact match rate for scalar ratings (↑)}
\end{minipage} & \begin{minipage}[b]{\linewidth}\centering
\textbf{±1 tolerance rate for scalar ratings (↑)}
\end{minipage} & \begin{minipage}[b]{\linewidth}\centering
\textbf{Emotion-type accuracy (↑)}
\end{minipage} \\
\midrule
\endhead
\bottomrule
\endlastfoot
\textbf{Full persona} & 0.785±0.022 & 1.526±0.065 & \textbf{20.9\%} &
59.1\% & 73.8\% \\
\textbf{Demographic information ablation} & \textbf{0.754±0.011} &
\textbf{1.508±0.022} & 20.5\% & \textbf{59.5\%} & \textbf{77.9\%} \\
\textbf{Personality information ablation} & 0.793±0.033 & 1.537±0.080 &
19.9\% & 58.2\% & 73.2\% \\
\textbf{Individualism-orientation ablation} & 0.779±0.046 & 1.512±0.098
& 20.0\% & 58.8\% & 73.8\% \\
\textbf{CoT} & 0.789±0.035 & 1.545±0.083 & 19.8\% & 57.2\% & 74.4\% \\
\textbf{Chinese baseline} & 0.860±0.076 & 1.729±0.197 & 20.8\% & 53.4\%
& 75.4\% \\
\textbf{Japanese baseline} & 0.835±0.049 & 1.638±0.108 & 19.5\% & 55.9\%
& 73.2\% \\
\textbf{American baseline} & 0.882±0.068 & 1.781±0.154 & 18.8\% & 53.1\%
& 75.3\% \\
\end{longtable}

\Needspace{0.40\textheight}
\begin{longtable}[]{@{}
  >{\centering\arraybackslash}m{(\columnwidth - 10\tabcolsep) * \real{0.2371}}
  >{\centering\arraybackslash}m{(\columnwidth - 10\tabcolsep) * \real{0.1443}}
  >{\centering\arraybackslash}m{(\columnwidth - 10\tabcolsep) * \real{0.1387}}
  >{\centering\arraybackslash}m{(\columnwidth - 10\tabcolsep) * \real{0.1861}}
  >{\centering\arraybackslash}m{(\columnwidth - 10\tabcolsep) * \real{0.1392}}
  >{\centering\arraybackslash}m{(\columnwidth - 10\tabcolsep) * \real{0.1546}}@{}}
\caption{Mean performance across the five models for Video 2 across conditions}\label{tab:app-c2}\\
\toprule
\begin{minipage}[b]{\linewidth}\centering
\textbf{Condition}
\end{minipage} & \begin{minipage}[b]{\linewidth}\centering
\textbf{Overall MAE (↓)}
\end{minipage} & \begin{minipage}[b]{\linewidth}\centering
\textbf{Scalar-rating MAE (↓)}
\end{minipage} & \begin{minipage}[b]{\linewidth}\centering
\textbf{Exact match rate for scalar ratings (↑)}
\end{minipage} & \begin{minipage}[b]{\linewidth}\centering
\textbf{±1 tolerance rate for scalar ratings (↑)}
\end{minipage} & \begin{minipage}[b]{\linewidth}\centering
\textbf{Emotion-type accuracy (↑)}
\end{minipage} \\
\midrule
\endfirsthead
\toprule
\begin{minipage}[b]{\linewidth}\centering
\textbf{Condition}
\end{minipage} & \begin{minipage}[b]{\linewidth}\centering
\textbf{Overall MAE (↓)}
\end{minipage} & \begin{minipage}[b]{\linewidth}\centering
\textbf{Scalar-rating MAE (↓)}
\end{minipage} & \begin{minipage}[b]{\linewidth}\centering
\textbf{Exact match rate for scalar ratings (↑)}
\end{minipage} & \begin{minipage}[b]{\linewidth}\centering
\textbf{±1 tolerance rate for scalar ratings (↑)}
\end{minipage} & \begin{minipage}[b]{\linewidth}\centering
\textbf{Emotion-type accuracy (↑)}
\end{minipage} \\
\midrule
\endhead
\bottomrule
\endlastfoot
\textbf{Full persona} & 0.857±0.035 & 1.756±0.089 & 16.6\% & 49.4\% &
77.5\% \\
\textbf{Demographic information ablation} & 0.901±0.025 & 1.910±0.083 &
13.8\% & 44.2\% & 80.8\% \\
\textbf{Personality information ablation} & 0.834±0.058 & 1.714±0.161 &
18.3\% & 51.9\% & 78.5\% \\
\textbf{Individualism-orientation ablation} & 0.842±0.022 & 1.738±0.094
& 17.5\% & 51.1\% & 78.8\% \\
\textbf{CoT} & 0.851±0.040 & 1.759±0.097 & 17.3\% & 50.0\% & 78.8\% \\
\textbf{Chinese baseline} & 0.795±0.067 & 1.627±0.081 & \textbf{23.0\%}
& \textbf{60.9\%} & 79.0\% \\
\textbf{Japanese baseline} & 0.849±0.082 & 1.793±0.213 & 17.5\% & 49.9\%
& 81.4\% \\
\textbf{American baseline} & 0.864±0.050 & 1.872±0.144 & 18.0\% & 49.8\%
& \textbf{84.3\%} \\
\end{longtable}

\Needspace{0.40\textheight}
\begin{longtable}[]{@{}
  >{\centering\arraybackslash}m{(\columnwidth - 10\tabcolsep) * \real{0.2371}}
  >{\centering\arraybackslash}m{(\columnwidth - 10\tabcolsep) * \real{0.1443}}
  >{\centering\arraybackslash}m{(\columnwidth - 10\tabcolsep) * \real{0.1405}}
  >{\centering\arraybackslash}m{(\columnwidth - 10\tabcolsep) * \real{0.1842}}
  >{\centering\arraybackslash}m{(\columnwidth - 10\tabcolsep) * \real{0.1392}}
  >{\centering\arraybackslash}m{(\columnwidth - 10\tabcolsep) * \real{0.1546}}@{}}
\caption{Mean performance across the five models for Video 3 across conditions}\label{tab:app-c3}\\
\toprule
\begin{minipage}[b]{\linewidth}\centering
\textbf{Condition}
\end{minipage} & \begin{minipage}[b]{\linewidth}\centering
\textbf{Overall MAE (↓)}
\end{minipage} & \begin{minipage}[b]{\linewidth}\centering
\textbf{Scalar-rating MAE (↓)}
\end{minipage} & \begin{minipage}[b]{\linewidth}\centering
\textbf{Exact match rate for scalar ratings (↑)}
\end{minipage} & \begin{minipage}[b]{\linewidth}\centering
\textbf{±1 tolerance rate for scalar ratings (↑)}
\end{minipage} & \begin{minipage}[b]{\linewidth}\centering
\textbf{Emotion-type accuracy (↑)}
\end{minipage} \\
\midrule
\endfirsthead
\toprule
\begin{minipage}[b]{\linewidth}\centering
\textbf{Condition}
\end{minipage} & \begin{minipage}[b]{\linewidth}\centering
\textbf{Overall MAE (↓)}
\end{minipage} & \begin{minipage}[b]{\linewidth}\centering
\textbf{Scalar-rating MAE (↓)}
\end{minipage} & \begin{minipage}[b]{\linewidth}\centering
\textbf{Exact match rate for scalar ratings (↑)}
\end{minipage} & \begin{minipage}[b]{\linewidth}\centering
\textbf{±1 tolerance rate for scalar ratings (↑)}
\end{minipage} & \begin{minipage}[b]{\linewidth}\centering
\textbf{Emotion-type accuracy (↑)}
\end{minipage} \\
\midrule
\endhead
\bottomrule
\endlastfoot
\textbf{Full persona} & 0.952±0.056 & 1.932±0.079 & \textbf{19.9\%} &
48.8\% & 73.4\% \\
\textbf{Demographic information ablation} & \textbf{0.902±0.054} &
\textbf{1.839±0.116} & 19.1\% & \textbf{50.3\%} & \textbf{75.4\%} \\
\textbf{Personality information ablation} & 0.969±0.065 & 1.982±0.105 &
17.6\% & 47.8\% & 74.1\% \\
\textbf{Individualism-orientation ablation} & 0.971±0.057 & 1.980±0.098
& 18.3\% & 47.7\% & 73.6\% \\
\textbf{CoT} & 0.950±0.041 & 1.933±0.078 & 18.6\% & 48.6\% & 73.8\% \\
\textbf{Chinese baseline} & 1.130±0.117 & 2.391±0.263 & 17.2\% & 42.5\%
& 75.3\% \\
\textbf{Japanese baseline} & 1.075±0.089 & 2.205±0.218 & 17.1\% & 41.0\%
& 71.7\% \\
\textbf{American baseline} & 1.175±0.062 & 2.474±0.162 & 14.6\% & 39.3\%
& 73.5\% \\
\end{longtable}

\Needspace{0.40\textheight}
\begin{longtable}[]{@{}
  >{\centering\arraybackslash}m{(\columnwidth - 10\tabcolsep) * \real{0.2371}}
  >{\centering\arraybackslash}m{(\columnwidth - 10\tabcolsep) * \real{0.1443}}
  >{\centering\arraybackslash}m{(\columnwidth - 10\tabcolsep) * \real{0.1368}}
  >{\centering\arraybackslash}m{(\columnwidth - 10\tabcolsep) * \real{0.1879}}
  >{\centering\arraybackslash}m{(\columnwidth - 10\tabcolsep) * \real{0.1392}}
  >{\centering\arraybackslash}m{(\columnwidth - 10\tabcolsep) * \real{0.1546}}@{}}
\caption{Mean performance across the five models for Video 4 across conditions}\label{tab:app-c4}\\
\toprule
\begin{minipage}[b]{\linewidth}\centering
\textbf{Condition}
\end{minipage} & \begin{minipage}[b]{\linewidth}\centering
\textbf{Overall MAE (↓)}
\end{minipage} & \begin{minipage}[b]{\linewidth}\centering
\textbf{Scalar-rating MAE (↓)}
\end{minipage} & \begin{minipage}[b]{\linewidth}\centering
\textbf{Exact match rate for scalar ratings (↑)}
\end{minipage} & \begin{minipage}[b]{\linewidth}\centering
\textbf{±1 tolerance rate for scalar ratings (↑)}
\end{minipage} & \begin{minipage}[b]{\linewidth}\centering
\textbf{Emotion-type accuracy (↑)}
\end{minipage} \\
\midrule
\endfirsthead
\toprule
\begin{minipage}[b]{\linewidth}\centering
\textbf{Condition}
\end{minipage} & \begin{minipage}[b]{\linewidth}\centering
\textbf{Overall MAE (↓)}
\end{minipage} & \begin{minipage}[b]{\linewidth}\centering
\textbf{Scalar-rating MAE (↓)}
\end{minipage} & \begin{minipage}[b]{\linewidth}\centering
\textbf{Exact match rate for scalar ratings (↑)}
\end{minipage} & \begin{minipage}[b]{\linewidth}\centering
\textbf{±1 tolerance rate for scalar ratings (↑)}
\end{minipage} & \begin{minipage}[b]{\linewidth}\centering
\textbf{Emotion-type accuracy (↑)}
\end{minipage} \\
\midrule
\endhead
\bottomrule
\endlastfoot
\textbf{Full persona} & \textbf{0.979±0.040} & 1.992±0.120 & 16.5\% &
44.0\% & 73.7\% \\
\textbf{Demographic information ablation} & 0.983±0.019 & 2.041±0.058 &
15.3\% & 43.6\% & 76.4\% \\
\textbf{Personality information ablation} & 0.980±0.028 &
\textbf{1.988±0.067} & \textbf{16.9\%} & 43.8\% & 73.3\% \\
\textbf{Individualism-orientation ablation} & 0.990±0.035 & 2.011±0.097
& 14.5\% & 43.1\% & 73.2\% \\
\textbf{CoT} & 0.980±0.022 & 1.995±0.066 & 15.6\% & 43.8\% & 73.6\% \\
\textbf{Chinese baseline} & 1.130±0.082 & 2.355±0.210 & 14.8\% & 41.0\%
& 73.5\% \\
\textbf{Japanese baseline} & 1.010±0.079 & 2.086±0.175 & 16.8\% & 43.2\%
& 75.0\% \\
\textbf{American baseline} & \textbf{0.979±0.024} & 2.048±0.060 &
\textbf{16.9\%} & \textbf{44.1\%} & \textbf{77.6\%} \\
\end{longtable}

\Needspace{0.40\textheight}
\begin{longtable}[]{@{}
  >{\centering\arraybackslash}m{(\columnwidth - 10\tabcolsep) * \real{0.2371}}
  >{\centering\arraybackslash}m{(\columnwidth - 10\tabcolsep) * \real{0.1373}}
  >{\centering\arraybackslash}m{(\columnwidth - 10\tabcolsep) * \real{0.1438}}
  >{\centering\arraybackslash}m{(\columnwidth - 10\tabcolsep) * \real{0.1879}}
  >{\centering\arraybackslash}m{(\columnwidth - 10\tabcolsep) * \real{0.1392}}
  >{\centering\arraybackslash}m{(\columnwidth - 10\tabcolsep) * \real{0.1546}}@{}}
\caption{Mean performance across the five models for Video 5 across conditions}\label{tab:app-c5}\\
\toprule
\begin{minipage}[b]{\linewidth}\centering
\textbf{Condition}
\end{minipage} & \begin{minipage}[b]{\linewidth}\centering
\textbf{Overall MAE (↓)}
\end{minipage} & \begin{minipage}[b]{\linewidth}\centering
\textbf{Scalar-rating MAE (↓)}
\end{minipage} & \begin{minipage}[b]{\linewidth}\centering
\textbf{Exact match rate for scalar ratings (↑)}
\end{minipage} & \begin{minipage}[b]{\linewidth}\centering
\textbf{±1 tolerance rate for scalar ratings (↑)}
\end{minipage} & \begin{minipage}[b]{\linewidth}\centering
\textbf{Emotion-type accuracy (↑)}
\end{minipage} \\
\midrule
\endfirsthead
\toprule
\begin{minipage}[b]{\linewidth}\centering
\textbf{Condition}
\end{minipage} & \begin{minipage}[b]{\linewidth}\centering
\textbf{Overall MAE (↓)}
\end{minipage} & \begin{minipage}[b]{\linewidth}\centering
\textbf{Scalar-rating MAE (↓)}
\end{minipage} & \begin{minipage}[b]{\linewidth}\centering
\textbf{Exact match rate for scalar ratings (↑)}
\end{minipage} & \begin{minipage}[b]{\linewidth}\centering
\textbf{±1 tolerance rate for scalar ratings (↑)}
\end{minipage} & \begin{minipage}[b]{\linewidth}\centering
\textbf{Emotion-type accuracy (↑)}
\end{minipage} \\
\midrule
\endhead
\bottomrule
\endlastfoot
\textbf{Full persona} & 0.766±0.033 & 1.603±0.074 & 19.6\% & 55.7\% &
82.5\% \\
\textbf{Demographic information ablation} & \textbf{0.752±0.023} &
\textbf{1.581±0.023} & \textbf{20.3\%} & 54.7\% & 83.3\% \\
\textbf{Personality information ablation} & 0.773±0.019 & 1.618±0.072 &
19.3\% & \textbf{55.9\%} & 82.3\% \\
\textbf{Individualism-orientation ablation} & 0.778±0.033 & 1.619±0.093
& 19.8\% & 55.8\% & 81.5\% \\
\textbf{CoT} & 0.768±0.034 & 1.603±0.093 & 19.4\% & 55.6\% & 82.1\% \\
\textbf{Chinese baseline} & 0.976±0.090 & 2.131±0.188 & 18.2\% & 46.2\%
& \textbf{83.9\%} \\
\textbf{Japanese baseline} & 0.878±0.101 & 1.786±0.235 & 17.3\% & 49.3\%
& 76.3\% \\
\textbf{American baseline} & 0.864±0.051 & 1.772±0.163 & 16.8\% & 50.7\%
& 77.8\% \\
\end{longtable}

\Needspace{0.40\textheight}
\begin{longtable}[]{@{}
  >{\centering\arraybackslash}m{(\columnwidth - 10\tabcolsep) * \real{0.2371}}
  >{\centering\arraybackslash}m{(\columnwidth - 10\tabcolsep) * \real{0.1443}}
  >{\centering\arraybackslash}m{(\columnwidth - 10\tabcolsep) * \real{0.1368}}
  >{\centering\arraybackslash}m{(\columnwidth - 10\tabcolsep) * \real{0.1879}}
  >{\centering\arraybackslash}m{(\columnwidth - 10\tabcolsep) * \real{0.1392}}
  >{\centering\arraybackslash}m{(\columnwidth - 10\tabcolsep) * \real{0.1546}}@{}}
\caption{Mean performance across the five models for Video 6 across conditions}\label{tab:app-c6}\\
\toprule
\begin{minipage}[b]{\linewidth}\centering
\textbf{Condition}
\end{minipage} & \begin{minipage}[b]{\linewidth}\centering
\textbf{Overall MAE (↓)}
\end{minipage} & \begin{minipage}[b]{\linewidth}\centering
\textbf{Scalar-rating MAE (↓)}
\end{minipage} & \begin{minipage}[b]{\linewidth}\centering
\textbf{Exact match rate for scalar ratings (↑)}
\end{minipage} & \begin{minipage}[b]{\linewidth}\centering
\textbf{±1 tolerance rate for scalar ratings (↑)}
\end{minipage} & \begin{minipage}[b]{\linewidth}\centering
\textbf{Emotion-type accuracy (↑)}
\end{minipage} \\
\midrule
\endfirsthead
\toprule
\begin{minipage}[b]{\linewidth}\centering
\textbf{Condition}
\end{minipage} & \begin{minipage}[b]{\linewidth}\centering
\textbf{Overall MAE (↓)}
\end{minipage} & \begin{minipage}[b]{\linewidth}\centering
\textbf{Scalar-rating MAE (↓)}
\end{minipage} & \begin{minipage}[b]{\linewidth}\centering
\textbf{Exact match rate for scalar ratings (↑)}
\end{minipage} & \begin{minipage}[b]{\linewidth}\centering
\textbf{±1 tolerance rate for scalar ratings (↑)}
\end{minipage} & \begin{minipage}[b]{\linewidth}\centering
\textbf{Emotion-type accuracy (↑)}
\end{minipage} \\
\midrule
\endhead
\bottomrule
\endlastfoot
\textbf{Full persona} & \textbf{0.716±0.021} & 1.388±0.054 & 23.0\% &
\textbf{62.4\%} & 75.8\% \\
\textbf{Demographic information ablation} & 0.764±0.040 & 1.523±0.139 &
20.8\% & 56.2\% & 77.2\% \\
\textbf{Personality information ablation} & 0.730±0.015 & 1.421±0.063 &
23.9\% & 60.7\% & 75.8\% \\
\textbf{Individualism-orientation ablation} & 0.720±0.018 &
\textbf{1.387±0.064} & 23.3\% & 61.8\% & 75.1\% \\
\textbf{CoT} & 0.727±0.014 & 1.413±0.052 & 23.4\% & 60.6\% & 75.7\% \\
\textbf{Chinese baseline} & 0.766±0.112 & 1.535±0.226 & 25.1\% & 58.4\%
& \textbf{77.7\%} \\
\textbf{Japanese baseline} & 0.892±0.152 & 1.778±0.386 & 19.2\% & 49.6\%
& 73.4\% \\
\textbf{American baseline} & 0.808±0.098 & 1.607±0.253 & 19.8\% & 54.2\%
& 75.6\% \\
\end{longtable}

\Needspace{0.40\textheight}
\begin{longtable}[]{@{}
  >{\centering\arraybackslash}m{(\columnwidth - 10\tabcolsep) * \real{0.2371}}
  >{\centering\arraybackslash}m{(\columnwidth - 10\tabcolsep) * \real{0.1373}}
  >{\centering\arraybackslash}m{(\columnwidth - 10\tabcolsep) * \real{0.1421}}
  >{\centering\arraybackslash}m{(\columnwidth - 10\tabcolsep) * \real{0.1897}}
  >{\centering\arraybackslash}m{(\columnwidth - 10\tabcolsep) * \real{0.1392}}
  >{\centering\arraybackslash}m{(\columnwidth - 10\tabcolsep) * \real{0.1546}}@{}}
\caption{Mean performance across the five models for Video 7 across conditions}\label{tab:app-c7}\\
\toprule
\begin{minipage}[b]{\linewidth}\centering
\textbf{Condition}
\end{minipage} & \begin{minipage}[b]{\linewidth}\centering
\textbf{Overall MAE (↓)}
\end{minipage} & \begin{minipage}[b]{\linewidth}\centering
\textbf{Scalar-rating MAE (↓)}
\end{minipage} & \begin{minipage}[b]{\linewidth}\centering
\textbf{Exact match rate for scalar ratings (↑)}
\end{minipage} & \begin{minipage}[b]{\linewidth}\centering
\textbf{±1 tolerance rate for scalar ratings (↑)}
\end{minipage} & \begin{minipage}[b]{\linewidth}\centering
\textbf{Emotion-type accuracy (↑)}
\end{minipage} \\
\midrule
\endfirsthead
\toprule
\begin{minipage}[b]{\linewidth}\centering
\textbf{Condition}
\end{minipage} & \begin{minipage}[b]{\linewidth}\centering
\textbf{Overall MAE (↓)}
\end{minipage} & \begin{minipage}[b]{\linewidth}\centering
\textbf{Scalar-rating MAE (↓)}
\end{minipage} & \begin{minipage}[b]{\linewidth}\centering
\textbf{Exact match rate for scalar ratings (↑)}
\end{minipage} & \begin{minipage}[b]{\linewidth}\centering
\textbf{±1 tolerance rate for scalar ratings (↑)}
\end{minipage} & \begin{minipage}[b]{\linewidth}\centering
\textbf{Emotion-type accuracy (↑)}
\end{minipage} \\
\midrule
\endhead
\bottomrule
\endlastfoot
\textbf{Full persona} & 0.703±0.018 & 1.407±0.048 & 25.8\% & 62.0\% &
79.3\% \\
\textbf{Demographic information ablation} & 0.716±0.052 & 1.451±0.126 &
23.0\% & 60.9\% & 80.2\% \\
\textbf{Personality information ablation} & 0.713±0.037 & 1.439±0.067 &
25.8\% & 61.4\% & 79.9\% \\
\textbf{Individualism-orientation ablation} & 0.703±0.020 & 1.409±0.053
& 26.4\% & 61.9\% & 79.4\% \\
\textbf{CoT} & \textbf{0.691±0.010} & \textbf{1.389±0.024} & 25.8\% &
\textbf{63.1\%} & 80.0\% \\
\textbf{Chinese baseline} & 0.866±0.108 & 1.822±0.228 & 25.8\% & 52.4\%
& \textbf{80.7\%} \\
\textbf{Japanese baseline} & 0.833±0.090 & 1.648±0.224 & 23.3\% & 53.7\%
& 74.1\% \\
\textbf{American baseline} & 0.788±0.068 & 1.585±0.181 & 22.3\% & 55.0\%
& 77.3\% \\
\end{longtable}

\Needspace{0.40\textheight}
\begin{longtable}[]{@{}
  >{\centering\arraybackslash}m{(\columnwidth - 10\tabcolsep) * \real{0.2371}}
  >{\centering\arraybackslash}m{(\columnwidth - 10\tabcolsep) * \real{0.1443}}
  >{\centering\arraybackslash}m{(\columnwidth - 10\tabcolsep) * \real{0.1368}}
  >{\centering\arraybackslash}m{(\columnwidth - 10\tabcolsep) * \real{0.1879}}
  >{\centering\arraybackslash}m{(\columnwidth - 10\tabcolsep) * \real{0.1392}}
  >{\centering\arraybackslash}m{(\columnwidth - 10\tabcolsep) * \real{0.1546}}@{}}
\caption{Mean performance across the five models for Video 8 across conditions}\label{tab:app-c8}\\
\toprule
\begin{minipage}[b]{\linewidth}\centering
\textbf{Condition}
\end{minipage} & \begin{minipage}[b]{\linewidth}\centering
\textbf{Overall MAE (↓)}
\end{minipage} & \begin{minipage}[b]{\linewidth}\centering
\textbf{Scalar-rating MAE (↓)}
\end{minipage} & \begin{minipage}[b]{\linewidth}\centering
\textbf{Exact match rate for scalar ratings (↑)}
\end{minipage} & \begin{minipage}[b]{\linewidth}\centering
\textbf{±1 tolerance rate for scalar ratings (↑)}
\end{minipage} & \begin{minipage}[b]{\linewidth}\centering
\textbf{Emotion-type accuracy (↑)}
\end{minipage} \\
\midrule
\endfirsthead
\toprule
\begin{minipage}[b]{\linewidth}\centering
\textbf{Condition}
\end{minipage} & \begin{minipage}[b]{\linewidth}\centering
\textbf{Overall MAE (↓)}
\end{minipage} & \begin{minipage}[b]{\linewidth}\centering
\textbf{Scalar-rating MAE (↓)}
\end{minipage} & \begin{minipage}[b]{\linewidth}\centering
\textbf{Exact match rate for scalar ratings (↑)}
\end{minipage} & \begin{minipage}[b]{\linewidth}\centering
\textbf{±1 tolerance rate for scalar ratings (↑)}
\end{minipage} & \begin{minipage}[b]{\linewidth}\centering
\textbf{Emotion-type accuracy (↑)}
\end{minipage} \\
\midrule
\endhead
\bottomrule
\endlastfoot
\textbf{Full persona} & 0.783±0.029 & 1.546±0.085 & 21.6\% & 57.3\% &
75.5\% \\
\textbf{Demographic information ablation} & 0.847±0.032 & 1.707±0.111 &
17.3\% & 51.8\% & \textbf{76.1\%} \\
\textbf{Personality information ablation} & 0.778±0.033 & 1.530±0.071 &
22.4\% & 58.0\% & 75.2\% \\
\textbf{Individualism-orientation ablation} & \textbf{0.769±0.026} &
\textbf{1.506±0.083} & 22.1\% & 58.5\% & 75.1\% \\
\textbf{CoT} & 0.770±0.017 & 1.511±0.067 & 22.4\% & 58.0\% & 75.3\% \\
\textbf{Chinese baseline} & 0.833±0.082 & 1.673±0.169 & 24.9\% & 59.3\%
& 76.0\% \\
\textbf{Japanese baseline} & 0.893±0.062 & 1.771±0.214 & 21.0\% & 53.0\%
& 72.6\% \\
\textbf{American baseline} & 0.863±0.087 & 1.731±0.267 & 20.5\% & 51.6\%
& 75.0\% \\
\end{longtable}

\Needspace{0.40\textheight}
\begin{longtable}[]{@{}
  >{\centering\arraybackslash}m{(\columnwidth - 10\tabcolsep) * \real{0.2371}}
  >{\centering\arraybackslash}m{(\columnwidth - 10\tabcolsep) * \real{0.1364}}
  >{\centering\arraybackslash}m{(\columnwidth - 10\tabcolsep) * \real{0.1430}}
  >{\centering\arraybackslash}m{(\columnwidth - 10\tabcolsep) * \real{0.1897}}
  >{\centering\arraybackslash}m{(\columnwidth - 10\tabcolsep) * \real{0.1392}}
  >{\centering\arraybackslash}m{(\columnwidth - 10\tabcolsep) * \real{0.1546}}@{}}
\caption{Mean performance across the five models for Video 9 across conditions}\label{tab:app-c9}\\
\toprule
\begin{minipage}[b]{\linewidth}\centering
\textbf{Condition}
\end{minipage} & \begin{minipage}[b]{\linewidth}\centering
\textbf{Overall MAE (↓)}
\end{minipage} & \begin{minipage}[b]{\linewidth}\centering
\textbf{Scalar-rating MAE (↓)}
\end{minipage} & \begin{minipage}[b]{\linewidth}\centering
\textbf{Exact match rate for scalar ratings (↑)}
\end{minipage} & \begin{minipage}[b]{\linewidth}\centering
\textbf{±1 tolerance rate for scalar ratings (↑)}
\end{minipage} & \begin{minipage}[b]{\linewidth}\centering
\textbf{Emotion-type accuracy (↑)}
\end{minipage} \\
\midrule
\endfirsthead
\toprule
\begin{minipage}[b]{\linewidth}\centering
\textbf{Condition}
\end{minipage} & \begin{minipage}[b]{\linewidth}\centering
\textbf{Overall MAE (↓)}
\end{minipage} & \begin{minipage}[b]{\linewidth}\centering
\textbf{Scalar-rating MAE (↓)}
\end{minipage} & \begin{minipage}[b]{\linewidth}\centering
\textbf{Exact match rate for scalar ratings (↑)}
\end{minipage} & \begin{minipage}[b]{\linewidth}\centering
\textbf{±1 tolerance rate for scalar ratings (↑)}
\end{minipage} & \begin{minipage}[b]{\linewidth}\centering
\textbf{Emotion-type accuracy (↑)}
\end{minipage} \\
\midrule
\endhead
\bottomrule
\endlastfoot
\textbf{Full persona} & 0.822±0.022 & 1.685±0.071 & 18.9\% & 51.5\% &
78.8\% \\
\textbf{Demographic information ablation} & 0.834±0.040 & 1.739±0.136 &
19.6\% & 51.3\% & 80.6\% \\
\textbf{Personality information ablation} & 0.873±0.029 & 1.770±0.079 &
19.7\% & 49.3\% & 76.0\% \\
\textbf{Individualism-orientation ablation} & 0.821±0.039 &
\textbf{1.673±0.079} & 19.4\% & \textbf{52.8\%} & 78.1\% \\
\textbf{CoT} & \textbf{0.817±0.028} & 1.683±0.046 & \textbf{19.8\%} &
51.6\% & 79.4\% \\
\textbf{Chinese baseline} & 0.997±0.104 & 2.166±0.245 & 17.6\% & 44.1\%
& \textbf{82.8\%} \\
\textbf{Japanese baseline} & 1.063±0.122 & 2.198±0.293 & 14.0\% & 42.3\%
& 73.8\% \\
\textbf{American baseline} & 1.319±0.291 & 2.857±0.789 & 10.9\% & 31.1\%
& 76.7\% \\
\end{longtable}

\Needspace{0.40\textheight}
\begin{longtable}[]{@{}
  >{\centering\arraybackslash}m{(\columnwidth - 10\tabcolsep) * \real{0.2371}}
  >{\centering\arraybackslash}m{(\columnwidth - 10\tabcolsep) * \real{0.1443}}
  >{\centering\arraybackslash}m{(\columnwidth - 10\tabcolsep) * \real{0.1368}}
  >{\centering\arraybackslash}m{(\columnwidth - 10\tabcolsep) * \real{0.1879}}
  >{\centering\arraybackslash}m{(\columnwidth - 10\tabcolsep) * \real{0.1392}}
  >{\centering\arraybackslash}m{(\columnwidth - 10\tabcolsep) * \real{0.1546}}@{}}
\caption{Mean performance across the five models for Video 10 across conditions}\label{tab:app-c10}\\
\toprule
\begin{minipage}[b]{\linewidth}\centering
\textbf{Condition}
\end{minipage} & \begin{minipage}[b]{\linewidth}\centering
\textbf{Overall MAE (↓)}
\end{minipage} & \begin{minipage}[b]{\linewidth}\centering
\textbf{Scalar-rating MAE (↓)}
\end{minipage} & \begin{minipage}[b]{\linewidth}\centering
\textbf{Exact match rate for scalar ratings (↑)}
\end{minipage} & \begin{minipage}[b]{\linewidth}\centering
\textbf{±1 tolerance rate for scalar ratings (↑)}
\end{minipage} & \begin{minipage}[b]{\linewidth}\centering
\textbf{Emotion-type accuracy (↑)}
\end{minipage} \\
\midrule
\endfirsthead
\toprule
\begin{minipage}[b]{\linewidth}\centering
\textbf{Condition}
\end{minipage} & \begin{minipage}[b]{\linewidth}\centering
\textbf{Overall MAE (↓)}
\end{minipage} & \begin{minipage}[b]{\linewidth}\centering
\textbf{Scalar-rating MAE (↓)}
\end{minipage} & \begin{minipage}[b]{\linewidth}\centering
\textbf{Exact match rate for scalar ratings (↑)}
\end{minipage} & \begin{minipage}[b]{\linewidth}\centering
\textbf{±1 tolerance rate for scalar ratings (↑)}
\end{minipage} & \begin{minipage}[b]{\linewidth}\centering
\textbf{Emotion-type accuracy (↑)}
\end{minipage} \\
\midrule
\endhead
\bottomrule
\endlastfoot
\textbf{Full persona} & \textbf{0.865±0.009} & \textbf{1.704±0.035} &
19.0\% & 52.4\% & 72.7\% \\
\textbf{Demographic information ablation} & 0.881±0.020 & 1.793±0.050 &
15.4\% & 47.5\% & 76.4\% \\
\textbf{Personality information ablation} & \textbf{0.865±0.021} &
1.714±0.058 & 19.5\% & 52.1\% & 73.3\% \\
\textbf{Individualism-orientation ablation} & 0.868±0.015 &
\textbf{1.704±0.022} & 18.7\% & \textbf{53.7\%} & 72.2\% \\
\textbf{CoT} & 0.866±0.023 & 1.714±0.057 & 18.9\% & 52.2\% & 73.3\% \\
\textbf{Chinese baseline} & 1.005±0.073 & 2.066±0.157 & \textbf{20.4\%}
& 49.6\% & 74.3\% \\
\textbf{Japanese baseline} & 0.868±0.053 & 1.776±0.141 & 17.6\% & 51.0\%
& \textbf{77.3\%} \\
\textbf{American baseline} & 0.919±0.027 & 1.899±0.077 & 16.2\% & 47.4\%
& \textbf{77.3\%} \\
\end{longtable}

\Needspace{0.40\textheight}
\begin{longtable}[]{@{}
  >{\centering\arraybackslash}m{(\columnwidth - 10\tabcolsep) * \real{0.2371}}
  >{\centering\arraybackslash}m{(\columnwidth - 10\tabcolsep) * \real{0.1364}}
  >{\centering\arraybackslash}m{(\columnwidth - 10\tabcolsep) * \real{0.1411}}
  >{\centering\arraybackslash}m{(\columnwidth - 10\tabcolsep) * \real{0.1915}}
  >{\centering\arraybackslash}m{(\columnwidth - 10\tabcolsep) * \real{0.1392}}
  >{\centering\arraybackslash}m{(\columnwidth - 10\tabcolsep) * \real{0.1546}}@{}}
\caption{Mean performance across the five models for Video 11 across conditions}\label{tab:app-c11}\\
\toprule
\begin{minipage}[b]{\linewidth}\centering
\textbf{Condition}
\end{minipage} & \begin{minipage}[b]{\linewidth}\centering
\textbf{Overall MAE (↓)}
\end{minipage} & \begin{minipage}[b]{\linewidth}\centering
\textbf{Scalar-rating MAE (↓)}
\end{minipage} & \begin{minipage}[b]{\linewidth}\centering
\textbf{Exact match rate for scalar ratings (↑)}
\end{minipage} & \begin{minipage}[b]{\linewidth}\centering
\textbf{±1 tolerance rate for scalar ratings (↑)}
\end{minipage} & \begin{minipage}[b]{\linewidth}\centering
\textbf{Emotion-type accuracy (↑)}
\end{minipage} \\
\midrule
\endfirsthead
\toprule
\begin{minipage}[b]{\linewidth}\centering
\textbf{Condition}
\end{minipage} & \begin{minipage}[b]{\linewidth}\centering
\textbf{Overall MAE (↓)}
\end{minipage} & \begin{minipage}[b]{\linewidth}\centering
\textbf{Scalar-rating MAE (↓)}
\end{minipage} & \begin{minipage}[b]{\linewidth}\centering
\textbf{Exact match rate for scalar ratings (↑)}
\end{minipage} & \begin{minipage}[b]{\linewidth}\centering
\textbf{±1 tolerance rate for scalar ratings (↑)}
\end{minipage} & \begin{minipage}[b]{\linewidth}\centering
\textbf{Emotion-type accuracy (↑)}
\end{minipage} \\
\midrule
\endhead
\bottomrule
\endlastfoot
\textbf{Full persona} & 0.856±0.038 & 1.776±0.089 & 15.1\% & 44.6\% &
79.3\% \\
\textbf{Demographic information ablation} & 0.920±0.057 & 1.959±0.140 &
11.2\% & 40.7\% & \textbf{81.3\%} \\
\textbf{Personality information ablation} & 0.856±0.077 & 1.779±0.186 &
15.6\% & 44.8\% & 79.5\% \\
\textbf{Individualism-orientation ablation} & 0.833±0.052 & 1.717±0.139
& 15.1\% & 46.6\% & 79.1\% \\
\textbf{CoT} & 0.845±0.038 & 1.765±0.085 & 13.6\% & 44.9\% & 80.5\% \\
\textbf{Chinese baseline} & \textbf{0.705±0.018} & \textbf{1.414±0.042}
& \textbf{25.3\%} & \textbf{65.8\%} & 79.5\% \\
\textbf{Japanese baseline} & 0.856±0.098 & 1.786±0.257 & 16.1\% & 46.5\%
& 80.0\% \\
\textbf{American baseline} & 0.901±0.066 & 1.893±0.162 & 15.9\% & 44.8\%
& 79.9\% \\
\end{longtable}

\Needspace{0.40\textheight}
\begin{longtable}[]{@{}
  >{\centering\arraybackslash}m{(\columnwidth - 10\tabcolsep) * \real{0.2371}}
  >{\centering\arraybackslash}m{(\columnwidth - 10\tabcolsep) * \real{0.1355}}
  >{\centering\arraybackslash}m{(\columnwidth - 10\tabcolsep) * \real{0.1421}}
  >{\centering\arraybackslash}m{(\columnwidth - 10\tabcolsep) * \real{0.1915}}
  >{\centering\arraybackslash}m{(\columnwidth - 10\tabcolsep) * \real{0.1392}}
  >{\centering\arraybackslash}m{(\columnwidth - 10\tabcolsep) * \real{0.1546}}@{}}
\caption{Mean performance across the five models for Video 12 across conditions}\label{tab:app-c12}\\
\toprule
\begin{minipage}[b]{\linewidth}\centering
\textbf{Condition}
\end{minipage} & \begin{minipage}[b]{\linewidth}\centering
\textbf{Overall MAE (↓)}
\end{minipage} & \begin{minipage}[b]{\linewidth}\centering
\textbf{Scalar-rating MAE (↓)}
\end{minipage} & \begin{minipage}[b]{\linewidth}\centering
\textbf{Exact match rate for scalar ratings (↑)}
\end{minipage} & \begin{minipage}[b]{\linewidth}\centering
\textbf{±1 tolerance rate for scalar ratings (↑)}
\end{minipage} & \begin{minipage}[b]{\linewidth}\centering
\textbf{Emotion-type accuracy (↑)}
\end{minipage} \\
\midrule
\endfirsthead
\toprule
\begin{minipage}[b]{\linewidth}\centering
\textbf{Condition}
\end{minipage} & \begin{minipage}[b]{\linewidth}\centering
\textbf{Overall MAE (↓)}
\end{minipage} & \begin{minipage}[b]{\linewidth}\centering
\textbf{Scalar-rating MAE (↓)}
\end{minipage} & \begin{minipage}[b]{\linewidth}\centering
\textbf{Exact match rate for scalar ratings (↑)}
\end{minipage} & \begin{minipage}[b]{\linewidth}\centering
\textbf{±1 tolerance rate for scalar ratings (↑)}
\end{minipage} & \begin{minipage}[b]{\linewidth}\centering
\textbf{Emotion-type accuracy (↑)}
\end{minipage} \\
\midrule
\endhead
\bottomrule
\endlastfoot
\textbf{Full persona} & 0.775±0.042 & 1.521±0.121 & 19.6\% & 55.9\% &
75.1\% \\
\textbf{Demographic information ablation} & 0.856±0.070 & 1.749±0.188 &
17.4\% & 46.7\% & 77.5\% \\
\textbf{Personality information ablation} & 0.745±0.084 & 1.449±0.216 &
21.5\% & 59.6\% & 75.3\% \\
\textbf{Individualism-orientation ablation} & 0.730±0.067 & 1.418±0.167
& 20.8\% & 60.3\% & 75.6\% \\
\textbf{CoT} & 0.765±0.042 & 1.499±0.114 & 20.7\% & 56.8\% & 75.4\% \\
\textbf{Chinese baseline} & 0.694±0.082 & 1.302±0.181 & 26.4\% & 67.7\%
& 73.5\% \\
\textbf{Japanese baseline} & 0.781±0.133 & 1.561±0.299 & 20.2\% & 56.4\%
& 76.9\% \\
\textbf{American baseline} & 0.923±0.225 & 1.928±0.524 & 17.7\% & 46.8\%
& \textbf{78.7\%} \\
\end{longtable}

\Needspace{0.40\textheight}
\begin{longtable}[]{@{}
  >{\centering\arraybackslash}m{(\columnwidth - 10\tabcolsep) * \real{0.2371}}
  >{\centering\arraybackslash}m{(\columnwidth - 10\tabcolsep) * \real{0.1443}}
  >{\centering\arraybackslash}m{(\columnwidth - 10\tabcolsep) * \real{0.1405}}
  >{\centering\arraybackslash}m{(\columnwidth - 10\tabcolsep) * \real{0.1842}}
  >{\centering\arraybackslash}m{(\columnwidth - 10\tabcolsep) * \real{0.1392}}
  >{\centering\arraybackslash}m{(\columnwidth - 10\tabcolsep) * \real{0.1546}}@{}}
\caption{Mean performance across the five models for Video 13 across conditions}\label{tab:app-c13}\\
\toprule
\begin{minipage}[b]{\linewidth}\centering
\textbf{Condition}
\end{minipage} & \begin{minipage}[b]{\linewidth}\centering
\textbf{Overall MAE (↓)}
\end{minipage} & \begin{minipage}[b]{\linewidth}\centering
\textbf{Scalar-rating MAE (↓)}
\end{minipage} & \begin{minipage}[b]{\linewidth}\centering
\textbf{Exact match rate for scalar ratings (↑)}
\end{minipage} & \begin{minipage}[b]{\linewidth}\centering
\textbf{±1 tolerance rate for scalar ratings (↑)}
\end{minipage} & \begin{minipage}[b]{\linewidth}\centering
\textbf{Emotion-type accuracy (↑)}
\end{minipage} \\
\midrule
\endfirsthead
\toprule
\begin{minipage}[b]{\linewidth}\centering
\textbf{Condition}
\end{minipage} & \begin{minipage}[b]{\linewidth}\centering
\textbf{Overall MAE (↓)}
\end{minipage} & \begin{minipage}[b]{\linewidth}\centering
\textbf{Scalar-rating MAE (↓)}
\end{minipage} & \begin{minipage}[b]{\linewidth}\centering
\textbf{Exact match rate for scalar ratings (↑)}
\end{minipage} & \begin{minipage}[b]{\linewidth}\centering
\textbf{±1 tolerance rate for scalar ratings (↑)}
\end{minipage} & \begin{minipage}[b]{\linewidth}\centering
\textbf{Emotion-type accuracy (↑)}
\end{minipage} \\
\midrule
\endhead
\bottomrule
\endlastfoot
\textbf{Full persona} & 0.826±0.020 & 1.640±0.051 & 21.0\% & 53.7\% &
74.7\% \\
\textbf{Demographic information ablation} & \textbf{0.800±0.014} &
1.621±0.053 & 19.2\% & 54.3\% & \textbf{77.8\%} \\
\textbf{Personality information ablation} & 0.831±0.036 & 1.651±0.103 &
20.7\% & 53.9\% & 74.7\% \\
\textbf{Individualism-orientation ablation} & 0.821±0.019 & 1.627±0.040
& 21.3\% & \textbf{54.6\%} & 74.6\% \\
\textbf{CoT} & 0.808±0.032 & \textbf{1.605±0.032} & \textbf{21.8\%} &
54.4\% & 75.4\% \\
\textbf{Chinese baseline} & 1.131±0.153 & 2.356±0.356 & 13.6\% & 39.1\%
& 73.2\% \\
\textbf{Japanese baseline} & 0.927±0.023 & 1.889±0.068 & 16.9\% & 47.3\%
& 75.0\% \\
\textbf{American baseline} & 0.901±0.066 & 1.855±0.152 & 18.0\% & 46.8\%
& 77.0\% \\
\end{longtable}%

\clearpage
\section{Results by domain and subdomain}\label{app:dimension-results}

\Needspace{0.40\textheight}
%

\end{document}